\documentclass[amsmath,showpacs,nofootinbib,11pt,superscriptaddress]{revtex4-2}
\usepackage{graphicx}
\usepackage{dcolumn}
\usepackage{bm}
\usepackage{subcaption}
\usepackage{color} 
\usepackage{slashed}
\usepackage{float}
\usepackage{amsfonts}
\usepackage{multirow}
\begin{document}
\raggedbottom
\setlength{\parskip}{0pt}
\renewcommand{\topfraction}{0.9}
\renewcommand{\bottomfraction}{0.8}
\renewcommand{\textfraction}{0.05}
\renewcommand{\floatpagefraction}{0.8}
\newcommand{\overlr}{\stackrel{\leftrightarrow}{\partial}}
\newcommand{\hs}{\hspace*{0.5cm}}
\newcommand{\vs}{\vspace*{0.5cm}}
\newcommand{\be}{\begin{equation}}
\newcommand{\ee}{\end{equation}}
\newcommand{\bea}{\begin{eqnarray}}
\newcommand{\eea}{\end{eqnarray}}
\newcommand{\ben}{\begin{enumerate}}
\newcommand{\een}{\end{enumerate}}
\newcommand{\bde}{\begin{widetext}}
\newcommand{\ede}{\end{widetext}}
\newcommand{\nn}{\nonumber}
\newcommand{\crn}{\nonumber \\}
\newcommand{\Tr}{\mathrm{Tr}}
\newcommand{\non}{\nonumber}
\newcommand{\noi}{\noindent}
\newcommand{\al}{\alpha}
\newcommand{\la}{\lambda}
\newcommand{\bet}{\beta}
\newcommand{\ga}{\gamma}
\newcommand{\va}{\varphi}
\newcommand{\om}{\omega}
\newcommand{\pa}{\partial}
\newcommand{\+}{\dagger}
\newcommand{\fr}{\frac}
\newcommand{\bc}{\begin{center}}
\newcommand{\ec}{\end{center}}
\newcommand{\Ga}{\Gamma}
\newcommand{\de}{\delta}
\newcommand{\De}{\Delta}
\newcommand{\ep}{\epsilon}
\newcommand{\varep}{\varepsilon}
\newcommand{\ka}{\kappa}
\newcommand{\La}{\Lambda}
\newcommand{\si}{\sigma}
\newcommand{\Si}{\Sigma}
\newcommand{\ta}{\tau}
\newcommand{\up}{\upsilon}
\newcommand{\Up}{\Upsilon}
\newcommand{\ze}{\zeta}
\newcommand{\ps}{\psi}
\newcommand{\Ps}{\Psi}
\newcommand{\ph}{\phi}
\newcommand{\vph}{\varphi}
\newcommand{\Ph}{\Phi}
\newcommand{\Om}{\Omega}
\newcommand{\AdrHEPC}{Phenikaa Institute for Advanced Study, Phenikaa University, Nguyen Trac, Duong Noi, Hanoi 100000, Vietnam}
\newcommand{\AdrH}{Institute of Physics, Vietnam Academy of Science and Technology, 10 Dao Tan, Giang Vo, Hanoi 100000, Vietnam}
\newcommand{\AdrTB}{Faculty of Natural Sciences-Technology, Tay Bac University, Quyet Tam Ward, Son La City, Son La, Vietnam}

\title{Phenomenology of the flavor-dependent $U(1)_X$ model\\ with an additional Higgs doublet}

\author{N. T. Duy}
\email{ntduy@iop.vast.vn}
\affiliation{\AdrH} 
\author{P. N. Thu}
\email{thupn@utb.edu.vn}
\affiliation{\AdrTB} 
\author{H. T. K. Thoa}
\email{hoangthoa1988@gmail.com}
\affiliation{Tran Quoc Tuan University - First Army Academy, Doai Phuong, Hanoi 100000, Vietnam}
\author{Van Que Tran}
\email{vqtran@phys.ncts.ntu.edu.tw}
\affiliation{Physics Division, National Center for Theoretical Sciences, National Taiwan University, Taipei 106319, Taiwan}
\affiliation{\AdrHEPC}
\author{Duong Van Loi}
\email{loi.duongvan@phenikaa-uni.edu.vn  (corresponding author)}
\affiliation{\AdrHEPC} 

\date{\today}

\begin{abstract}
We investigate the flavor-dependent $U(1)_X$ extension of the Standard Model, in which anomaly cancellation fixes the number of fermion generations to exactly three and requires three right-handed neutrinos, naturally accommodating radiative neutrino masses and two-component dark matter. An additional Higgs doublet enables quark mixing through renormalizable interactions. The resulting mass textures suppress the mixing of the right-handed bottom quark with the first two generations by quark mass ratios, reducing left--right contributions to CP violation in kaon mixing and allowing TeV-scale $U(1)_X$ breaking, as favored by thermal dark matter. For a right-handed down-type quark rotation identical to the CKM matrix, our scan finds viable points only for a fermion and a singlet-like scalar with strongly hierarchical breaking scales. The scalar coupling responsible for the vacuum expectation value of the additional doublet and the portal couplings of the singlets induce Higgs--singlet mixing, which controls the spin-independent scattering of right-handed-neutrino dark matter off nucleons. Direct-detection experiments exclude nearly all scanned points with an admixture above $10^{-3}$. An accidental Goldstone boson with tree-level flavor-changing couplings to quarks is excluded in the massless limit by meson decays with missing energy but can acquire a mass of a few tens of GeV through a dimension-nine operator. Its exchange competes with that of the new gauge boson in $B$-meson mixing and affects the lowest breaking scales. We identify viable TeV-scale dark matter regions that pass a one-loop test of the vacuum along the singlet directions, part of which can be probed by next-generation xenon experiments.
\end{abstract}

\maketitle

\section{Introduction}
The Standard Model (SM) successfully describes a wide range of experimental data. Nevertheless, it accounts for neither the small neutrino masses inferred from oscillation experiments~\cite{McDonald:2016ixn, Kajita:2016cak} nor the observed abundance of dark matter (DM)~\cite{Bertone:2004pz, Planck:2018vyg}, and provides no explanation for the existence of exactly three fermion generations~\cite{ParticleDataGroup:2026mpi}. Although these problems are not necessarily related, it is natural to seek a common origin, such as a new gauge symmetry that distinguishes fermion flavors, governs neutrino mass generation, and ensures DM stability.

Extended gauge symmetries have been extensively explored in this context. Left--right symmetric models and models based on $SU(3)_C \otimes SU(3)_L \otimes U(1)_X$ (3--3--1) or $SU(3)_C \otimes SU(4)_L \otimes U(1)_X$ (3--4--1)~\cite{Pati:1974yy, Mohapatra:1974hk, Pisano:1992bxx, Frampton:1992wt, Foot:1992rh, Valle:1983dk, Montero:1992jk, Foot:1994ym, Pisano:1994tf, Palcu:2011tw, Long:2016lmj, Fonseca:2016tbn, Nam:2020twn, VanLoi:2020xcq} generally involve numerous new particles, whereas extensions by a single Abelian factor offer a more economical alternative. Representative examples include gauged $U(1)_{B-L}$~\cite{Davidson:1978pm,Marshak:1979fm,Mohapatra:1980qe,Heeck:2014zfa}, flavor-dependent symmetries such as $U(1)_{L_\mu-L_\tau}$~\cite{Heeck:2011wj} and dark gauge symmetries $U(1)_D$~\cite{Lindner:2013awa, VanDong:2020cjf, VanLoi:2020kdk, VanDong:2023xbd}. In such extensions, neutrino masses and DM are naturally connected through the scotogenic mechanism~\cite{Tao:1996vb, Ma:2006km, Cai:2017jrq}, in which a discrete symmetry forbids tree-level neutrino mass generation while stabilizing the DM candidate. This symmetry may emerge as a remnant of a spontaneously broken $U(1)$~\cite{Lindner:2011it}. Extended gauge sectors incorporating Higgs-portal DM have also been investigated~\cite{Baek:2013dwa, Okada:2010wd}.

In Refs.~\cite{VanLoi:2023pkt, VanLoi:2023utt, VanLoi:2023kgl, VanLoi:2024ptt, Duy:2024txy, VanLoi:2025fmy, Loi:2026uvx} we investigated a $U(1)_X$ extension of the SM in which the $X$ charge is flavor universal in the SM lepton sector but distinguishes the third quark generation from the first two. Remarkably, anomaly cancellation requires three right-handed neutrinos $\nu_{1,2,3R}$ and fixes the number of fermion generations to three~\cite{VanLoi:2023utt}. Spontaneous $U(1)_X$ breaking leaves a residual $\mathbb{Z}_2$ symmetry under which $\nu_{1,2R}$ and several new scalars are odd, while active neutrino masses arise at one loop. The model accommodates two-component DM\footnote{For multicomponent DM, see, e.g., Refs.~\cite{Zurek:2008qg, Bhattacharya:2013hva, DEramo:2010keq, Aoki:2012ub, Bhattacharya:2019fgs}. Assuming that the local DM density fractions follow the cosmological abundances, the direct-detection signal of each component is weighted by its relic abundance fraction $\xi_i=\Omega_i/\Omega_{\rm DM}$~\cite{Herrero-Garcia:2017vrl}.}, consisting of the lightest $\mathbb{Z}_2$-odd particle and $\nu_{3R}$, with the stability of the latter ensured by gauge invariance at the renormalizable level~\cite{Loi:2026uvx}. A limitation of the original model, however, is that quark mixing between the third generation and the first two requires nonrenormalizable operators~\cite{VanLoi:2023utt}.

In this work, we replace these operators with renormalizable interactions by introducing an additional Higgs doublet $\Phi$ charged under $U(1)_X$. In conventional two-Higgs-doublet models with a gauged $U(1)$, the doublet charges are typically chosen to forbid scalar-mediated flavor-changing neutral currents (FCNCs)~\cite{Ko:2012hd, Ko:2014uka}. Here, by contrast, the $X$ charge of $\Phi$ is fixed by the requirement of generating quark mixing otherwise forbidden by the flavor-dependent gauge symmetry. Its vacuum expectation value (VEV) is induced by the quartic coupling $\la\,H^\dagger\Phi\chi_1\chi_2^*$, where $\chi_{1,2}$ are the singlets responsible for $U(1)_X$ breaking. The same coupling sets the leading mass scale of the additional doublet-like scalars, which mediate tree-level FCNCs alongside the new gauge boson $Z_2$, and induces mixing between the SM-like Higgs boson and the singlets, providing an additional Higgs portal for DM--nucleon scattering. Consequently, flavor observables and DM direct detection depend on a common scalar coupling, although the latter also receives contributions from the portal couplings of the singlets.

The phenomenological analysis yields three main results. First, the structure of the quark mass matrices constrains the right-handed down-type quark rotation matrix $V_{d_R}$, which governs the left--right contributions to FCNCs mediated by the flavor-dependent neutral gauge boson $Z_2$ and additional Higgs scalars~\cite{Langacker:2000ju, Langacker:2008yv, Buras:2013ooa}. In particular, the mixing of $b_R$ with $s_R$ and $d_R$ is suppressed by the mass ratios $m_s/m_b$ and $m_d/m_b$, respectively. Using the latest SM predictions, lattice inputs~\cite{Brod:2019rzc, FLAG:2024oxs}, and experimental measurements~\cite{ParticleDataGroup:2026mpi}, we find that a $U(1)_X$ breaking scale of a few TeV remains viable. By contrast, assuming $V_{d_R}=V_{\rm CKM}$, where $V_{\rm CKM}$ is the Cabibbo--Kobayashi--Maskawa (CKM) matrix, $Z_2$ exchange alone pushes $\La_1$ above $13$~TeV through $\varepsilon_K$ for $\La_2/\La_1\leq1.5$.

Second, an accidental global $U(1)$ symmetry of the renormalizable scalar potential gives rise to a physical Goldstone boson $\mathcal{G}$. In the original model~\cite{VanLoi:2023utt}, this state was assumed to interact with the SM only through the Higgs portal, in which case it could contribute to dark radiation~\cite{Weinberg:2013kea} and be associated with DM phenomenology~\cite{Garcia-Cely:2013nin, Bernal:2015bla}. However, the generation-dependent charges give rise to tree-level flavor-changing couplings of $\mathcal{G}$ to quarks, irrespective of the presence of $\Phi$, as for a familon or a flavored axion. Searches for $B\to K$ and $K\to\pi$ decays with missing energy~\cite{MartinCamalich:2020dfe}, together with constraints from red-giant cooling~\cite{Capozzi:2020cbu}, exclude a massless $\mathcal{G}$ for TeV-scale $U(1)_X$ breaking. Such unwanted Goldstone bosons can be avoided by gauging the corresponding symmetry~\cite{Celis:2015ara} or suitably assigning the gauge charges~\cite{Crivellin:2015lwa}. Here, instead, we exploit the fact that accidental global symmetries can generally be broken by higher-dimensional gauge-invariant operators~\cite{Rothstein:1992rh, Choudhury:2020cpm}. In our model, the leading pure-singlet operator, $\chi_1^5\chi_2^{*4}$, can generate a mass of a few tens of GeV for $\mathcal{G}$, allowing it to decay promptly without introducing additional light fields or violating the symmetries responsible for DM stability. The exchange of the massive $\mathcal{G}$ contributes to $B$-meson mixing and thus relates $m_{\mathcal{G}}$ to the lowest allowed breaking scales.

Third, the additional Higgs doublet can significantly enhance the direct-detection prospects of right-handed-neutrino DM. Since Majorana fermions couple to $Z_2$ only through axial-vector interactions~\cite{Okada:2018ktp}, the leading spin-independent (SI) scattering contribution arises from Higgs--singlet mixing~\cite{Okada:2010wd, Kanemura:2011vm}. In the absence of $\Phi$, such mixing originates solely from the portal couplings neglected in Ref.~\cite{Loi:2026uvx}. The coupling $\la$ provides a second source, which exists even if the portal couplings are small and can raise the cross section far above the current limits of LZ~\cite{LZ:2024zvo}, XENONnT~\cite{XENON:2025vwd} and PandaX-4T~\cite{PandaX:2024qfu}. For portal couplings of order $0.1$, however, the mixing they induce is usually the larger one. The thermal relic abundance of $\nu_{3R}$, together with the perturbativity requirement on its Majorana Yukawa coupling, limits $\La_2$ from above, and that of $\nu_{1R}$ limits $\La_1$. These model-dependent restrictions complement the generic unitarity bound on thermal relics~\cite{Griest:1989wd, Smirnov:2019ngs}. For $V_{d_R}$ predicted by the quark mass textures, they are compatible with the flavor constraints in both DM scenarios. For $V_{d_R}=V_{\rm CKM}$, viable points are found only in the scenario with scalar DM, in which $\La_1$ is not limited by the abundance, and only for $\La_2\ll\La_1$. A heavy right-handed neutrino also destabilizes the scalar potential through its loop contribution, so that the stability of the vacuum has to be tested beyond tree level. The viable parameter space features DM masses from the lower end of our scan, $0.5$~TeV, up to about $24$~TeV, with part of this space lying within the projected sensitivity of XLZD~\cite{XLZD:2024nsu}.

The remainder of this paper is organized as follows. In Sects.~\ref{sec:model} and~\ref{sec:fermion}, we introduce the model and discuss fermion mass generation, including the structure of quark mixing. Collider and electroweak precision constraints are examined in Sects.~\ref{sec:collider} and~\ref{sec:EW}, respectively. Sect.~\ref{sec:fcnc} investigates FCNCs, extending the analysis of Ref.~\cite{Duy:2024txy}. The phenomenology of the accidental Goldstone boson is addressed in Sect.~\ref{sec:goldstone}, while the two-component DM scenarios of Ref.~\cite{Loi:2026uvx} are revisited in Sect.~\ref{sec:DM}. We present our conclusions in Sect.~\ref{sec:conclusion} and collect technical details in the appendices.

\section{\label{sec:model}The model}
\subsection{Flavor-dependent $U(1)_X$ gauge symmetry and anomaly cancellation}
We extend the SM gauge symmetry by an additional Abelian factor $U(1)_X$. The $X$ charge is defined as a nontrivial flavor-dependent combination of baryon ($B$) and lepton ($L$) numbers,
\be X=3z\left\{B\cos\left[\pi\frac{a^2(a-1)}{2}\right]-\fr{L}{3}\right\},\ee
where $a$ denotes the fermion generation index and $z$ is a nonzero normalization constant. Since the cosine factor is periodic with period four for integer $a$, the charge assignment exhibits a $\mathbb{Z}_2$-type structure in flavor space. Parameterizing the total number of fermion generations as $N_f=4x-y$, with $x=1,2,3,\cdots$ and $y=0,1,2,3$, the $[SU(2)_L]^2U(1)_X$ anomaly coefficient, obtained by summing over all left-handed doublets, reads 
\be[SU(2)_L]^2U(1)_X \sim \sum_{\mathrm{doublets}}X_{f_L}=\left\{\begin{array}{ll}2xz &\text{ if }y=0,3,\\
2(x\mp 1)z&\text{ if }y=1,2.\end{array}\right.\ee
Remarkably, this anomaly vanishes if and only if $x=y=1$, which uniquely predicts the existence of exactly three fermion generations, in agreement with observation~\cite{ParticleDataGroup:2026mpi}.

The remaining anomalies are obtained by summing over all chiral fermions, 
\bea [\text{Gravity}]^2U(1)_X&\sim&\sum_\text{fermions}(X_{f_L}-X_{f_R})=-3z,\\ {}[U(1)_X]^3&\sim&\sum_\text{fermions}(X^3_{f_L}-X^3_{f_R})=-3z^3,\eea
so additional chiral states are required for anomaly cancellation. This can be naturally achieved by introducing three right-handed neutrinos $\nu_{1,2,3R}$ with charge assignments $X(\nu_{1,2R})=-4z$ and $X(\nu_{3R})=5z$. With this choice, all gauge and gravitational anomalies cancel exactly.\footnote{A simpler universal assignment $X(\nu_{1,2,3R})=-z$ would cancel the anomalies with a more minimal scalar sector, but would not automatically provide viable DM candidates in the present setup.} All fermion multiplets and their corresponding $X$ charges are summarized in Table~\ref{fermion}.

\begin{table}[t]
\bc
\begin{tabular}{l|cccccccccccc}
\hline\hline
Multiplet &$l_{aL}=\begin{pmatrix}
\nu_{aL}\\e_{aL}
\end{pmatrix}$ & $e_{aR}$ & $q_{\al L}=\begin{pmatrix} u_{\al L}\\ d_{\al L}\end{pmatrix}$ & $u_{\al R}$ & $d_{\al R}$ & $q_{3L}=\begin{pmatrix} u_{3L}\\ d_{3L}\end{pmatrix}$ & $u_{3R}$ & $d_{3R}$ & $\nu_{1,2R}$ & $\nu_{3R}$\\
\hline
$U(1)_X$ &$-z$ & $-z$ & $z$ & $z$ & $z$ & $-z$ & $-z$ & $-z$ & $-4z$ & $5z$\\
\hline\hline
\end{tabular}
\caption[]{\label{fermion}Fermion multiplets and their $X$ charge assignments, where $a=1,2,3$ and $\al=1,2$ denote family indices.}
\ec
\end{table}

Concerning the scalar sector, in addition to the SM Higgs doublet $H$, we consider two complex singlets $\chi_1$ and $\chi_2$. Their VEVs break the $U(1)_X$ symmetry and generate Majorana masses for the right-handed neutrinos. To generate a nontrivial quark flavor structure within a renormalizable framework, an additional scalar doublet $\Phi$ is introduced. It allows tree-level Yukawa couplings that mix the third quark generation with the first two, from which the CKM matrix can be reproduced (Sect.~\ref{sec:fermion}). After spontaneous symmetry breaking, these scalar fields develop VEVs as
\be
\langle H\rangle=\frac{1}{\sqrt2}\begin{pmatrix}
0\\
v_1
\end{pmatrix},
\hs
\langle \Phi\rangle=\frac{1}{\sqrt2}\begin{pmatrix}
0\\
v_2
\end{pmatrix},
\hs
\langle\chi_1\rangle=\frac{\Lambda_1}{\sqrt2},
\hs
\langle\chi_2\rangle=\frac{\Lambda_2}{\sqrt2},
\ee
where $v_1^2+v_2^2=v^2\simeq(246~\mathrm{GeV})^2$ and $\La_{1,2}\gg v$, ensuring consistency with electroweak precision data~\cite{ParticleDataGroup:2026mpi}.

The $U(1)_X$ charge assignments forbid Dirac neutrino Yukawa couplings at the renormalizable level. Consequently, neutrino masses are naturally suppressed and arise radiatively via the scotogenic mechanism. To realize this setup, we introduce two inert scalars: an $SU(2)_L$ doublet $\phi$ and a singlet $\eta$, both charged under $U(1)_X$. 
After symmetry breaking, the gauge structure leaves a residual discrete symmetry under which these inert fields are odd and which also stabilizes the lightest dark-sector particle. The complete scalar field content and the corresponding quantum numbers are summarized in Table~\ref{scalar}.

\begin{table}[t]
\bc
\begin{tabular}{l|cccccccc}
\hline\hline
Multiplet & $SU(3)_C\otimes SU(2)_L\otimes U(1)_Y$ & $U(1)_X$\\ \hline 
$H=(H^+,H^0)^T$ & $(1, 2,1/2)$ & $0$\\
$\Ph=(\Ph^+,\Ph^0)^T$ & $(1, 2,1/2)$ & $2z$\\
$\chi_1$ & $(1, 1,0)$ & $8z$\\
$\chi_2$ & $(1, 1,0)$ & $10z$\\
$\ph=(\ph^0,\ph^-)^T$ & $(1, 2,-1/2)$ & $3z$\\
$\eta$ & $(1, 1,0)$ & $-5z$\\
\hline\hline
\end{tabular}
\caption[]{\label{scalar}Scalar multiplets and their quantum numbers.}
\ec
\end{table}

\subsection{Residual discrete symmetry and its implications for two-component dark matter}
The VEVs of $\chi_{1,2}$ spontaneously break the continuous $U(1)_X$ gauge symmetry down to a discrete subgroup. Because the scalar charges are proportional to $z$, the invariance condition $R\langle\chi_{1,2}\rangle=\langle\chi_{1,2}\rangle$ for $R=e^{i\vartheta X}$ restricts $\vartheta$ to integer multiples of $\pi/z$, leaving an exact $\mathbb{Z}_2$ remnant. Taking into account the intrinsic spin parity $p_s=(-1)^{2s}$, which is preserved by Lorentz symmetry, the effective conserved parity of the model can be written as
\be
\mathbb{Z}_2=\{1,p\}, \hs p=(-1)^{X/z+2s}.
\ee
Under this $\mathbb{Z}_2$, which is the same as in Ref.~\cite{VanLoi:2023utt}, all SM fields, $\nu_{3R}$, $\Phi$, and $\chi_{1,2}$ are even ($p=+1$), while $\nu_{\alpha R}$ ($\alpha=1,2$), together with the inert scalars $\phi$ and $\eta$, are odd ($p=-1$).

Because $\mathbb{Z}_2$ originates as an exact remnant of the broken gauge symmetry, 
the lightest $\mathbb{Z}_2$-odd particle is automatically stable and constitutes a DM candidate. Moreover, gauge invariance forbids all renormalizable interactions containing an odd number of $\nu_{3R}$ fields. The renormalizable Lagrangian thus conserves the parity $\nu_{3R}\to-\nu_{3R}$, which renders $\nu_{3R}$ stable as well. The lowest-dimensional operators that violate this parity, such as $\bar l_L\tilde H\nu_{3R}\chi_1^{*2}\chi_2$, have dimension seven. We assume that they are generated, if at all, only at a very high scale; a lifetime above $10^{28}$~s requires a scale above approximately $3\times10^{12}$~GeV. The model therefore admits two possible realizations of two-component DM: (i) a two-fermion (2F) scenario, in which $\nu_{3R}$ and the lightest $\mathbb{Z}_2$-odd fermion jointly account for the observed relic abundance; and (ii) a fermion--scalar (FS) scenario, where $\nu_{3R}$ coexists with the lightest $\mathbb{Z}_2$-odd scalar.

\subsection{Scalar potential and mass spectrum}
Given the scalar field content listed in Table~\ref{scalar}, the most general renormalizable scalar potential consistent with the gauge symmetry takes the form
\bea V &=& \mu_1^2H^\dag H + \mu_2^2\Ph^\dag\Ph + \mu^2_3\chi_1^*\chi_1 + \mu^2_4\chi_2^*\chi_2 + \la_1(H^\dag H)^2 + \la_2(\Ph^\dag\Ph)^2 + \la_3(\chi_1^*\chi_1)^2 \crn 
&&+ \la_4(\chi_2^*\chi_2)^2 + \la_5(H^\dag H)(\Ph^\dag\Ph) + \la_6(H^\dag\Ph)(\Ph^\dag H) + (H^\dag H)[\la_7(\chi_1^*\chi_1) + \la_8(\chi_2^*\chi_2)] \crn
&& + (\Ph^\dag\Ph)[\la_9(\chi_1^*\chi_1) + \la_{10}(\chi_2^*\chi_2)]+ \la_{11}(\chi_1^*\chi_1)(\chi_2^*\chi_2)+ (\la H^\dag\Ph\chi_1\chi_2^*+\mathrm{H.c.})\crn
&&+\mu^2_5\ph^\dag\ph + \mu^2_6\eta^*\eta + \la_{12}(\ph^\dag\ph)^2 + \la_{13}(\eta^*\eta)^2 + (H^\dag H)[\la_{14}(\ph^\dag\ph) + \la_{15}(\eta^*\eta)] \crn 
&&+ (\Ph^\dag\Ph)[\la_{16}(\ph^\dag\ph) + \la_{17}(\eta^*\eta)] + (\chi_1^*\chi_1)[\la_{18}(\ph^\dag\ph) + \la_{19}(\eta^*\eta)]\crn
&&+ (\chi_2^*\chi_2)[\la_{20}(\ph^\dag\ph) + \la_{21}(\eta^*\eta)]+ \la_{22}(\ph^\dag\ph)(\eta^*\eta) + \la_{23}(H^\dag\ph)(\ph^\dag H)\crn
&&+ \la_{24}(\Ph^\dag\ph)(\ph^\dag\Ph)+(\kappa_1 \Ph\ph\eta+\kappa_2\eta\eta\chi_2+\la'H\phi\chi_1^*\eta^*+\la''\Ph\phi\chi_2^*\eta^*+\mathrm{H.c.}),\label{poten}\eea
where the $\la$'s are dimensionless couplings, while the $\mu$'s and $\kappa$'s carry mass dimension.

The Hermiticity of the scalar potential requires all parameters to be real, except for $\la$, $\la'$, $\la''$, $\kappa_1$, and $\kappa_2$. By rephasing the six complex scalar fields and using the minimization conditions, all VEVs, $\la$, $\kappa_1$, and $\kappa_2$ can be taken real, while $\la'$ and $\la''$ may act as sources of CP violation in the scalar potential. In this work, for simplicity, we assume $\la'$ to be real and set $\la''=0$. The two couplings play the same role: in the mass matrices of the inert scalars, $\la''$ only replaces $\la'\La_1v_1$ by $\la'\La_1v_1+\la''\La_2v_2$. Additionally, for the scalar potential to be physically viable, it must be bounded from below and possess a stable minimum that yields the desired pattern of spontaneous symmetry breaking. The conditions for boundedness from below along individual field directions and pairs of field directions are~\cite{Kannike:2016fmd},
\begin{align}
&\la_{1,2,3,4,12,13} > 0, \label{bfb1}\\
&\la_7 > -2\sqrt{\la_1\la_3},\quad \la_8 > -2\sqrt{\la_1\la_4}, \quad \la_9 > -2\sqrt{\la_2\la_3},\quad  \la_{10} > -2\sqrt{\la_2\la_4},\quad \la_{11} > -2\sqrt{\la_3\la_4},\\
&\la_{15} > - 2\sqrt{\la_1\la_{13}},\quad \la_{17} > - 2\sqrt{\la_2\la_{13}},\quad \la_{18} > - 2\sqrt{\la_3\la_{12}},\quad \la_{19} > - 2\sqrt{\la_3\la_{13}},\\
&\la_{20} > - 2\sqrt{\la_4\la_{12}},\quad \la_{21} > - 2\sqrt{\la_4\la_{13}},\quad \la_{22} > - 2\sqrt{\la_{12}\la_{13}},\quad \la_5 +\la_6\Theta(-\la_6) > - 2\sqrt{\la_1\la_2},\\
&\la_{14} +\la_{23}\Theta(-\la_{23}) > - 2\sqrt{\la_1\la_{12}},\quad \la_{16} +\la_{24}\Theta(-\la_{24}) > - 2\sqrt{\la_2\la_{12}},\label{bfb5}
\end{align}
where $\Theta(x)$ is the Heaviside step function. These conditions are necessary but not sufficient, since $\la$ multiplies four different fields and does not enter them. The term $\la H^\dag\Ph\chi_1\chi_2^*$ lowers the quartic potential by up to $2|\la||H||\Ph||\chi_1||\chi_2|$, which limits $|\la|$ to $2(\la_1\la_2\la_3\la_4)^{1/4}$ if the mixed quartic couplings vanish. In the numerical analysis we therefore minimize the quartic part of $V$ over all field directions. We also require $\mu^2_{5,6}>0$ and positive squared masses for all scalars, so that $\langle\phi\rangle=\langle\eta\rangle=0$ and the residual $\mathbb{Z}_2$ symmetry is preserved, and we demand that this vacuum be the deepest minimum of the tree-level potential. The latter requirement restricts the trilinear coupling $\kappa_2$, because a large $\kappa_2$ lowers the potential along $\eta$ and can produce a deeper minimum with $\langle\eta\rangle\neq0$. The parameters $\mu^2_{1,2,3,4}$ are fixed by the minimization conditions below. In the region of interest the mass term of $\Ph$ in the presence of the singlet VEVs, $\mu_2^2+(\la_9\La_1^2+\la_{10}\La_2^2)/2\simeq|\la|\La_1\La_2v_1/(2v_2)$, is positive, i.e. $\langle\Ph\rangle$ is induced through $\la$.

These conditions refer to the tree-level potential and are not sufficient here. The relic abundance requires a heavy $\nu_{3R}$ and thus a Yukawa coupling $f^\nu_{33}$ of order one or larger (Sect.~\ref{sec:DM}), whose loop contribution lowers the potential at large $\chi_2$. This follows from the running of $\la_4$,
\be 16\pi^2\frac{d\la_4}{d\ln\mu}\supset6(10zg_X)^4-(f^\nu_{33})^4+2\la_{20}^2+\la_{21}^2,\label{betala4}\ee
in which the gauge and inert-scalar terms have the opposite sign; the same holds for $\la_3$ with $f^\nu_{11,22}$, $8zg_X$ and $\la_{18,19}$. In the numerical analysis we therefore add the one-loop potential~\cite{Coleman:1973jx} as a function of the singlet fields $x_{1,2}=\sqrt2|\chi_{1,2}|$,
\be V_1(x_1,x_2)=\sum_i\frac{n_i}{64\pi^2}M_i^4(x_1,x_2)\ln M_i^2(x_1,x_2)+V_{\rm ct},\label{V1loop}\ee
with $n_i=3$ for $Z_2$, $-2$ for each right-handed neutrino and $1$ for each real scalar. The counterterms $V_{\rm ct}$, a general even polynomial of fourth order, are fixed by the condition that the VEVs and the tree-level masses remain unchanged, and the result does not depend on the renormalization scale. The doublets and the inert fields are kept at their vacuum values, the Goldstone modes of the singlets are omitted, and negative squared masses enter the logarithm with their absolute value. We accept a parameter point only if the potential has no point deeper than our vacuum for $x_i<3\La_i$. The effect of a larger field range is given in Sect.~\ref{sec:DMsum}.

To determine the scalar spectrum, we expand the neutral components around their VEVs as 
\bea H &=& \begin{pmatrix}
H^+\\
\frac{1}{\sqrt2}(v_1+S_1+iA_1)
\end{pmatrix},\hs \Ph = \begin{pmatrix}
\Ph^+\\
\frac{1}{\sqrt2}(v_2+S_2+iA_2)
\end{pmatrix},\label{ExpVEVdou}\\
\chi_1 &=& \frac{1}{\sqrt2}(\La_1 +S_3+iA_3),\hs
\chi_2 = \frac{1}{\sqrt2}(\La_2+S_4+iA_4), \label{ExpVEVsig}\\
\ph &=& \begin{pmatrix}
\frac{1}{\sqrt2}(S_5+iA_5)\\ \ph^-
\end{pmatrix},\hs \eta = \frac{1}{\sqrt2}(S_6+iA_6).\eea
Applying the minimization conditions of the scalar potential, we obtain
\bea 2\la_1 v_1^3+\la\La_1\La_2v_2+v_1[(\la_5+\la_6)v_2^2+\la_7\La_1^2+\la_8\La_2^2+2\mu_1^2]&=&0,\label{mini1}\\
 2\la_2 v_2^3+\la\La_1\La_2v_1+v_2[(\la_5+\la_6)v_1^2+\la_9\La_1^2+\la_{10}\La_2^2+2\mu_2^2]&=&0,\\
 \la\La_2v_1v_2+\la_7\La_1 v_1^2+\La_1(2\la_3\La_1^2+\la_9v_2^2+\la_{11}\La_2^2+2\mu_3^2)&=&0,\\
 \la\La_1v_1v_2+\la_8\La_2 v_1^2+\La_2(2\la_4\La_2^2+\la_{10}v_2^2+\la_{11}\La_1^2+2\mu_4^2)&=&0. \label{mini2}\eea
These relations allow the parameters $\mu_{1,2,3,4}^2$ to be expressed in terms of the VEVs and quartic couplings.
 
The mass-squared matrix in the $\mathbb{Z}_2$-even and CP-even neutral scalar basis $(S_1,\,S_2,\,S_3,\,S_4)$ is obtained as  
 \be M_S^2=\left(
\begin{array}{cccc}
 \fr{4\la_1v_1^3-\la\La_1\La_2v_2}{2v_1} & \frac{\la\La_1 \La_2+2(\la_5+\la_6)v_1v_2}{2} & \frac{\la\La_2v_2+ 2\la_7\La_1v_1}{2} & \frac{\la\La_1v_2+ 2\la_8\La_2v_1}{2} \\
 \frac{\la\La_1 \La_2+2(\la_5+\la_6)v_1v_2}{2} & \fr{4\la_2v_2^3-\la\La_1\La_2v_1}{2 v_2} & \frac{\la\La_2v_1+ 2\la_9\La_1v_2}{2} & \frac{\la\La_1v_1+ 2\la_{10}\La_2v_2}{2} \\
 \frac{\la\La_2v_2+ 2\la_7\La_1v_1}{2} & \frac{\la\La_2v_1+ 2\la_9\La_1v_2}{2} & \fr{4\la_3\La_1^3-\la\La_2v_1 v_2}{2\La_1} & \frac{\la v_1 v_2+2\la_{11}\La_1\La_2}{2} \\
 \frac{\la\La_1v_2+2\la_8\La_2 v_1}{2} & \frac{\la\La_1v_1+2\la_{10}\La_2 v_2}{2}& \frac{\la v_1 v_2+ 2\la_{11}\La_1\La_2}{2} & \fr{4\la_4\La_2^3-\la\La_1v_1 v_2}{2\La_2} \\
\end{array}
\right).\ee
At leading order in the hierarchy $v_{1,2}\ll\La_{1,2}$, the above mass matrix yields a massless scalar state,
$ H_1 = c_{\theta_1}S_1 + s_{\theta_1}S_2$, with $t_{\theta_1}=v_2/v_1$, and three heavy scalar states with masses given by  
\bea H_2 & =& s_{\theta_1}S_1 - c_{\theta_1}S_2, \hs  m^2_{H_2} = -\fr{\la\La_1\La_2}{s_{2\theta_1}}, \\
H_3 &=& c_\varphi S_3 - s_\varphi S_4, \hs  m^2_{H_3}= \la_3\La_1^2+\la_4\La_2^2 - \sqrt{(\la_3\La_1^2-\la_4\La_2^2)^2+\la_{11}^2\La_1^2\La_2^2},\\
 H_4 &=& s_\varphi S_3 + c_\varphi S_4, \hs
 m^2_{H_4}= \la_3\La_1^2+\la_4\La_2^2 + \sqrt{(\la_3\La_1^2-\la_4\La_2^2)^2+\la_{11}^2\La_1^2\La_2^2}. \eea
 Positivity of $m_{H_2}^2$ requires $\la<0$. Here $t_{2\varphi} = \la_{11}\La_1\La_2/(\la_4\La_2^2-\la_3\La_1^2)$. At the next-to-leading order, the masses receive corrections of order $v_{1,2}^2$. In particular, $H_1$ acquires a mass at the electroweak scale. It is identified with the SM-like Higgs boson and is denoted by $h$ in the following, whereas the heavy states $H_{2,3,4}$ correspond to new scalars.

For the $\mathbb{Z}_2$-even and CP-odd neutral scalars $(A_1,\,A_2,\,A_3,\,A_4)$, the mass-squared matrix takes the form
 \be M_A^2=-\fr \la 2\left(
\begin{array}{cccc}
 \La_1\La_2\frac{v_2}{v_1} & -\La_1\La_2 & -\La_2v_2 & \La_1v_2 \\
 -\La_1\La_2 & \La_1\La_2\frac{v_1}{v_2} & \La_2v_1 & -\La_1v_1 \\
 -\La_2v_2 & \La_2v_1 & v_1v_2\frac{\La_2}{\La_1} & -v_1v_2 \\
 \La_1v_2 & -\La_1v_1 & -v_1v_2 & v_1v_2\frac{\La_1}{\La_2} \\
\end{array}
\right).\label{MA2} \ee
This mass matrix yields a physical pseudoscalar state $\mathcal{A}$ with mass of order $\La_{1,2}$,
\be \mathcal{A}\simeq s_{\theta_1}A_1-c_{\theta_1}A_2,\hs m^2_\mathcal{A}=-\la\left(\frac{\La_1\La_2}{s_{2\theta_1}}+\fr{v_1v_2}{s_{2\theta_2}}\right), \ee
which again implies $\la<0$. The matrix $M_A^2$ also contains three massless eigenstates,
\be G_{Z_1} = c_{\theta_1}A_1+s_{\theta_1}A_2,\hs G_{Z_2}\simeq\frac{4c_{\theta_2}A_3+5s_{\theta_2}A_4}{(16c^2_{\theta_2}+25s^2_{\theta_2})^{1/2}},\hs
\mathcal{G} \simeq \frac{5s_{\theta_2}A_3-4c_{\theta_2}A_4}{(16c^2_{\theta_2}+25s^2_{\theta_2})^{1/2}}, \ee
where $t_{\theta_2}=\La_2/\La_1$. Here, $G_{Z_1}$ and $G_{Z_2}$ denote the Goldstone bosons absorbed by the neutral gauge bosons $Z_1$ and $Z_2$, respectively, while $\mathcal{G}$ remains as a physical Goldstone boson arising from a spontaneously broken accidental global symmetry. It is massless for the potential~(\ref{poten}) and acquires a mass from the explicit breaking discussed in Sect.~\ref{sec:goldstone}. The doublet components of $\mathcal{G}$, of order $v/\La$ with $\La\sim\La_{1,2}$, are not shown here. They are kept in the numerical analysis and give rise to the couplings of $\mathcal{G}$ to the SM fermions, which are derived in Sect.~\ref{sec:goldstone}.

For the charged $\mathbb{Z}_2$-even scalars $(H^{\pm},\Phi^{\pm})$, the corresponding mass-squared matrix reads
\be M_C^2 = -\fr{\la\La_1\La_2+\la_6v_1v_2}{2}\begin{pmatrix}
v_2/v_1 & -1 \\
-1 & v_1/v_2
\end{pmatrix}.
 \ee
This mass matrix yields a massless state $G^\pm_{W}$, corresponding to the Goldstone bosons absorbed by the charged gauge bosons $W^\pm$, and a physical singly-charged scalar $\mathcal{H}^\pm_1$ with mass of order $\La_{1,2}$, namely
 \bea G^\pm_{W} &=& c_{\theta_1}H^{\pm} + s_{\theta_1}\Phi^{\pm}, \\
 \mathcal{H}^\pm_1 &=& s_{\theta_1}H^{\pm} - c_{\theta_1}\Phi^{\pm},\hs m^2_{\mathcal{H}^{\pm}_1} = -\frac{\la\La_1\La_2+\la_6v_1v_2}{s_{2\theta_1}}.\eea
 
The expressions above, obtained at leading order in $v_{1,2}/\La_{1,2}$, are used for illustration only; the masses $m_\mathcal{A}$ and $m_{\mathcal{H}^{\pm}_1}$ are exact, since $M_A^2$ and $M_C^2$ have rank one. In the numerical analysis we diagonalize $M_S^2$ exactly, $S_i=\sum_aZ_{hia}H_a$ with $H_a=(h,H_2,H_3,H_4)$, and we fix $\la_1$ such that $m_h=125$~GeV is an eigenvalue. We identify $H_2$ with the heavy state of largest doublet content and order the remaining states as $m_{H_3}<m_{H_4}$. The Higgs--singlet admixture of the SM-like Higgs boson, $Z_{h31}^2+Z_{h41}^2$, controls the scattering of the right-handed neutrinos on nucleons and, together with the mixing of $h$ with $H_2$, the Higgs coupling modifiers.

Concerning the $\mathbb{Z}_2$-odd scalar sector, a singly-charged physical field is directly obtained, $\mathcal{H}^\pm_2 = \phi^\pm$, with mass
\be m^2_{\mathcal{H}_2^\pm} = \mu_5^2+\fr 1 2 [(\la_{14}+\la_{23})v_1^2+(\la_{16}+\la_{24})v_2^2+\la_{18}\La_1^2+\la_{20}\La_2^2],\ee
which is of order $\La_{1,2}$. Additionally, the neutral scalars, $S_5$ and $S_6$, as well as $A_5$ and $A_6$, mix pairwise with mass-squared matrices
\be M_{R,I}^2 = \begin{pmatrix}
M_\phi^2 & \mp\frac{\kappa_1v_2}{\sqrt2}-\frac{\la'\La_1v_1}{2}\\
\mp\frac{\kappa_1v_2}{\sqrt2}-\frac{\la'\La_1v_1}{2}&M_\eta^2\pm\sqrt2 \kappa_2\La_2\end{pmatrix},  \ee
where $M_{\phi(\eta)}^2=\mu_{5(6)}^2+\fr 1 2(\la_{14(15)}v_1^2+\la_{16(17)}v_2^2+\la_{18(19)}\La_1^2+\la_{20(21)}\La_2^2)$. Diagonalizing these matrices yields four physical states
\bea R_1 &=& c_{\theta_R}S_5-s_{\theta_R}S_6,\hs R_2 = s_{\theta_R}S_5+c_{\theta_R}S_6,\\
I_1 &=& c_{\theta_I}A_5-s_{\theta_I}A_6,\hs I_2 = s_{\theta_I}A_5+c_{\theta_I}A_6,\eea
with masses
\bea m_{R_1,I_1}^2 &=& M_\phi^2 - \frac{\fr 1 4(\sqrt2 \kappa_1v_2\pm\la'\La_1v_1)^2}{M_\eta^2-M_\phi^2\pm\sqrt2 \kappa_2\La_2},\\
m_{R_2,I_2}^2 &=& M_\eta^2\pm\sqrt2 \kappa_2\La_2 + \frac{\fr 1 4(\sqrt2 \kappa_1v_2\pm\la'\La_1v_1)^2}{M_\eta^2-M_\phi^2\pm\sqrt2 \kappa_2\La_2}, \eea
assuming that $\kappa_1v_2,\ \la'\La_1v_1\ll M_{\phi,\eta}^2\sim \kappa_2\La_2\sim\La^2_{1,2}$. This assumption is natural since the soft parameters $\kappa_{1,2}$ are not protected by any symmetry and can naturally lie at the symmetry-breaking scale. The mixing angles are given by
\be t_{2\theta_{R,I}} = \frac{\mp \sqrt2 \kappa_1v_2 -\la'\La_1v_1}{M_\eta^2-M_\phi^2\pm\sqrt2 \kappa_2\La_2}. \ee
Away from scalar mass degeneracies, the mixing angles $\theta_{R,I}$ and the relative mass splitting $(m_{R_1}-m_{I_1})/(m_{R_1}+m_{I_1})$ are suppressed by $v_{1,2}/\La_{1,2}$ and its square, respectively.

\subsection{\label{sec:gauge}Gauge sector}
The gauge boson masses arise from the scalar kinetic terms, $\sum_S (D^\mu S)^\dagger (D_\mu S)$, where $S$ runs over all scalar multiplets in the model. The covariant derivative is defined as   
\be D_\mu = \pa_\mu + i g_s t_m G_{m\mu}+ i g T_i W_{i \mu}+ i g_Y Y B_\mu + i g_X X C_\mu,\label{coder}\ee
where $(g_s,g,g_Y,g_X)$, $(t_m,T_i,Y,X)$, and $(G_m,W_i,B,C)$ denote the gauge couplings, generators, and gauge bosons associated with the gauge group $SU(3)_C \otimes SU(2)_L \otimes U(1)_Y \otimes U(1)_X$, respectively. Since the gauge symmetry contains two Abelian factors, the kinetic mixing term $-\fr{\delta}{2} B_{\mu\nu} C^{\mu\nu}$ is gauge invariant and therefore allowed in the Lagrangian. Here, $\delta$ is a dimensionless parameter describing the kinetic mixing between the two $U(1)$ gauge bosons. The requirement of a positive-definite kinetic energy implies $|\delta|<1$. The relevant kinetic terms can be brought into canonical form,
\be \mathcal{L} \supset -\fr 1 4 B_{\mu\nu} B^{\mu\nu}-\fr 1 4 C_{\mu\nu} C^{\mu\nu}-\fr{\delta}{2} B_{\mu\nu} C^{\mu\nu}=-\frac14 \hat B_{\mu\nu} \hat B^{\mu\nu}
-\frac14 \hat C_{\mu\nu} \hat C^{\mu\nu},\ee 
by means of the non-unitary transformation $\hat B_\mu = B_\mu + \delta C_\mu$ and $\hat C_\mu = \sqrt{1-\delta^2}\, C_\mu$.

The charged gauge bosons, defined as $W^\pm=(W_1\mp i W_2)/\sqrt{2}$, acquire the mass $m^2_W=g^2v^2/4$. In contrast, the neutral gauge bosons mix with one another. 
In the canonical basis $(W_{3},\,\hat{B},\,\hat{C})$, the corresponding mass-squared matrix takes the form
\bea
M^2=O^T_\delta\left(%
\begin{array}{ccc}
  \frac{1}{4}g^2v^2 & -\frac{1}{4}gg_Yv^2 & -gg_Xv_2^2z \\
  -\frac{1}{4}gg_Yv^2 & \frac{1}{4}g^2_Yv^2 & g_Yg_Xv_2^2z \\
  -gg_Xv_2^2z & g_Yg_Xv_2^2z & 4g^2_X(16\La_1^2+25\La_2^2+v_2^2)z^2 \\
\end{array}%
\right)O_\delta,\label{addddd}
\eea
where $O_\delta$ relates the canonical basis to the original one, $(W_3\ B\ C)^T=O_\delta (W_3\ \hat{B}\ \hat{C})^T$, i.e. $B=\hat B-\delta(1-\delta^2)^{-1/2}\hat C$ and $C=(1-\delta^2)^{-1/2}\hat C$.

The mass matrix $M^2$ possesses a zero eigenvalue corresponding to the photon mass. The associated eigenstate (photon field) is given by $A=s_W W_3+c_W\hat{B}$, where the Weinberg angle is defined by $t_W=g_Y/g$. The orthogonal combination, $Z=c_W W_3-s_W\hat{B}$, corresponds to the SM-like $Z$ boson. In the new basis $(A,\, Z,\, \hat{C})$, the photon field $A$ decouples from the remaining states. The fields $Z$ and $\hat{C}$ mix through a $2\times 2$ submatrix with elements
\bea m^2_Z &=& \frac{g^2v^2}{4c^2_W},\hs m^2_{Z\hat{C}} = \frac{g(g_Yv^2\delta-4g_Xv_2^2z)}{4c_W\sqrt{1-\delta^2}},\\
 m^2_{\hat{C}} &=& \frac{16g_X^2(16\La_1^2+25\La_2^2+v_2^2)z^2-g_Y\delta(8g_Xv_2^2z-g_Yv^2\delta)}{4(1-\delta^2)}.\eea 
The mass eigenstates are $Z_1=c_\ep Z-s_\ep\hat C$ and $Z_2=s_\ep Z+c_\ep\hat C$, where the mixing angle $\ep$ and the gauge boson masses are approximately given by
\bea t_{2\ep} &\simeq& \frac{g\sqrt{1-\delta^2}(g_Yv^2\delta-4g_Xv_2^2z)}{8c_Wg_X^2(16\La_1^2+25\La_2^2)z^2} ,\\
m^2_{Z_1} &\simeq& \frac{g^2v^2}{4c^2_W}\left[1-\frac{(g_Yv^2\delta-4g_Xv_2^2z)^2}{16g_X^2v^2(16\La_1^2+25\La_2^2)z^2}\right],\hs 
m^2_{Z_2} \simeq \frac{4g_X^2(16\La_1^2+25\La_2^2)z^2}{1-\delta^2}.\eea

The $Z_1$ boson is identified with the SM-like $Z$ boson. Its mixing with the new neutral gauge boson originates from two sources: the kinetic mixing parameterized by $\delta$ and the mass mixing induced by $v_2$. These two contributions cancel each other when $\delta = \delta_0\equiv4g_Xv_2^2z/(g_Yv^2)$. In the numerical analysis we set $z=1$, i.e. absorbing $z$ into $g_X$, and adopt the choice $\delta=\delta_0$, requiring $\delta_0\leq0.1$ (Sect.~\ref{sec:EW}). The neutral gauge-boson mass matrix is then diagonal without approximation: $\epsilon=0$, $Z_1=Z$ has the SM mass and couplings at tree level, and
\be m^2_{Z_2}=\frac{4g_X^2z^2}{1-\delta_0^2}\left(16\La_1^2+25\La_2^2+\frac{v_1^2v_2^2}{v^2}\right),\label{mZ2exact}\ee
where the last term, of relative size $\lesssim10^{-5}$, is neglected. The kinetic mixing is included in the couplings of $Z_2$ to fermions and scalars.

\section{\label{sec:fermion}Fermion masses and gauge interactions}
\subsection{Charged fermion masses}
\begin{figure}[t]
\centering
\includegraphics[scale=1]{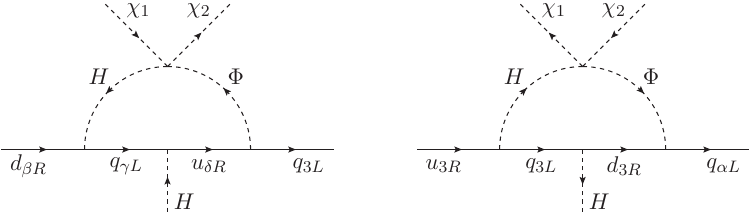}
\caption{\label{loopquark}One-loop Feynman diagrams responsible for the radiative generation of the $(3,\beta)$ entries of $M_d$ (left) and the $(\alpha,3)$ entries of $M_u$ (right).}
\end{figure}

Once the scalar fields acquire their VEVs, mass terms for the charged fermions arise from the Yukawa sector. The relevant interactions are given by
\bea \mathcal{L} &\supset& h^e_{ab}\bar{l}_{aL}H e_{bR}+ h^d_{\al \beta} \bar{q}_{\al L}H d_{\beta R}+ h^u_{\al \beta} \bar{q}_{\al L} \tilde{H} u_{\beta R} +h^d_{33}\bar{q}_{3L}H d_{3R}+ h^u_{33} \bar{q}_{3L} \tilde{H} u_{3R} 
\crn
&&+ h^d_{\al 3} \bar{q}_{\al L} \Ph d_{3 R}+ h^u_{3\beta } \bar{q}_{3L} \tilde{\Ph}u_{\beta R} + \mathrm{H.c.},\label{yu2}\eea
where $a,b=1,2,3$ and $\alpha,\beta=1,2$. The charged-lepton mass matrix, $(M_e)_{ab}=-h^e_{ab}v_1/\sqrt2$, is generated entirely at tree level. In the quark sector, the gauge charges determine which entries of the mass matrices appear at tree level. The diagonal entries and the entries $(1,2)$ and $(2,1)$ come from the Yukawa couplings with $H$. The entries $(\al,3)$ of the down-type quark mass matrix $M_d$ and $(3,\bet)$ of the up-type quark mass matrix $M_u$ come from the Yukawa couplings with $\Phi$. The entries $(3,\bet)$ of $M_d$ and $(\al,3)$ of $M_u$ are absent at tree level and are induced at one loop through the coupling $\la$, as illustrated in Fig.~\ref{loopquark}. We write them in terms of effective Yukawa couplings, $\la h^u_{3\delta}h^{*u}_{\gamma\delta}h^d_{\gamma\beta}\langle H\rangle\langle\chi_1\rangle\langle\chi_2\rangle/16\pi^2m_{\mathcal{H}}^2\equiv h^d_{3\bet}\langle \Phi\rangle$ and $\la h^d_{\al 3}h^{*d}_{33}h^u_{33}\langle H\rangle\langle\chi_1\rangle\langle\chi_2\rangle/16\pi^2m_{\mathcal{H}}^2\equiv h^u_{\al 3}\langle \Phi\rangle$, where $m_{\mathcal{H}}$ is the mass scale of the heavy scalars. The down- and up-type quark mass matrices are then
\be
M_d = -\frac{v_1}{\sqrt{2}} \begin{pmatrix} h_{11}^d & h_{12}^d & h_{13}^dt_{\theta_1} \\
	h_{21}^d & h_{22}^d & h_{23}^dt_{\theta_1} \\ h^d_{31}t_{\theta_1} & h^d_{32}t_{\theta_1} & h^d_{33}
\end{pmatrix}, \hs
M_u = -\frac{v_1}{\sqrt{2}} \begin{pmatrix} h_{11}^u & h_{12}^u &  h^u_{13}t_{\theta_1} \\
	h_{21}^u & h_{22}^u &  h^u_{23}t_{\theta_1} \\ h_{31}^ut_{\theta_1} & h_{32}^ut_{\theta_1} & h^u_{33}
\end{pmatrix}.\label{Mquark}
\ee

The loop-induced entries are negligible. Although the ratio $\langle\chi_1\rangle\langle\chi_2\rangle/m_{\mathcal{H}}^2$ is of order one, they contain the loop factor $1/(16\pi^2)$, the coupling $\la$ and further Yukawa couplings. Moreover, $d_{\bet R}$ couples at tree level only through $h^d_{\ga\bet}$, so that every radiative contribution to $(M_d)_{3\bet}$ is proportional to the small couplings of the first two generations and at most of order $|\la|m_s/(16\pi^2)\lesssim4\times10^{-4}$~GeV for $|\la|\leq1$, with $m_s$ at the TeV scale. We neglect these entries in the following, since the tree-level ones alone can reproduce all quark masses and the CKM matrix.

The above mass matrices are diagonalized by means of biunitary transformations, $V_{f_L}^\dag M_f V_{f_R}={\rm diag}(m_{f_1},m_{f_2},m_{f_3})$ with $f=e,u,d$, where the unitary matrices $V_{f_{L,R}}$ relate the interaction basis to the mass eigenstates, $f_{aL,R}=[V_{f_{L,R}}]_{ai}f_{iL,R}$, with $e_i=(e,\mu,\tau)$, $d_i=(d,s,b)$, and $u_i=(u,c,t)$. The CKM matrix is $V_{\rm CKM}=V_{u_L}^\dag V_{d_L}$.

The zeros of Eq.~(\ref{Mquark}) fix the part of the rotation matrices that is relevant for FCNCs. Since $(M_d)_{3\bet}=0$, the relation $M_d=V_{d_L}\,\mathrm{diag}(m_d,m_s,m_b)\,V_{d_R}^\dagger$ implies that the third row of $V_{d_R}$ is proportional to $(V_{d_L})_{3i}\,m_{d_i}$. In the same way, $(M_u)_{\al 3}=0$ implies that the third row of $V_{u_L}$ is proportional to $(V_{u_R})_{3i}m_{u_i}$. Provided that $(V_{u_R})_{33}$ is not strongly suppressed, the mixing of the left-handed up and charm quarks with the top quark is suppressed by $m_u/m_t$ and $m_c/m_t$, respectively. The third-generation mixing in the CKM matrix thus originates from the down quarks, $(V_{d_L})_{3i}\simeq V_{ti}$, and for the right-handed down quarks we obtain
\be |(V_{d_R})_{32}|\simeq\frac{m_s}{m_b}\,|V_{ts}|\simeq8\times10^{-4},\hs |(V_{d_R})_{31}|\simeq\frac{m_d}{m_b}\,|V_{td}|\simeq8\times10^{-6}.\label{VdRpred}\ee
Rotations among the first two generations remain free, but they drop out of the FCNCs because these generations have the same $X$ charges. For the FCNCs we can therefore set $V_{d_L}=V_{\rm CKM}$, $V_{u_L}=1$ and, up to the small entries of Eq.~(\ref{VdRpred}), $V_{d_R}=1$. Only the rotation of the right-handed up quarks, given by the ratios $(M_u)_{3\bet}/m_t$, is not predicted.

\subsection{Neutrino masses}
The right-handed neutrinos acquire Majorana masses at tree level from the Yukawa interactions $\fr12f^\nu_{\al\bet}\bar{\nu}^c_{\al R}\nu_{\bet R}\chi_1+\fr12f^\nu_{33}\bar{\nu}^c_{3R}\nu_{3R}\chi_2^*+\mathrm{H.c.}$ The corresponding mass Lagrangian is given by
\be \mathcal{L} \supset -\fr 1 2\begin{pmatrix}
\bar{\nu}_{1R}^c & \bar{\nu}_{2R}^c \end{pmatrix} \begin{pmatrix}
M_{11}&M_{12}\\M_{12}&M_{22} \end{pmatrix}\begin{pmatrix}
\nu_{1R}\\\nu_{2R} \end{pmatrix} -\fr 1 2 M_3 \bar{\nu}^c_{3R} \nu_{3R} +\mathrm{H.c.},\ee
where $M_{\al\bet}=-f^\nu_{\al\bet}\La_1/\sqrt2$ and $M_3=-f^\nu_{33}\La_2/\sqrt2$. The state $\nu_{3R}$ does not mix with $\nu_{1,2R}$ and has the mass $M_3$. 
The $2\times2$ Majorana mass matrix in the $(\nu_{1R},\nu_{2R})$ sector is diagonalized by a unitary matrix $V_N$, 
\be \nu_{\al R} = (V_N)_{\al\bet} N_{\bet R},\hs \al,\bet=1,2,\ee
yielding two physical mass eigenstates $N_{1R}$ and $N_{2R}$ with masses $M_{1}$ and $M_{2}$, respectively.

\begin{figure}[t]
\centering
\includegraphics[scale=1.1]{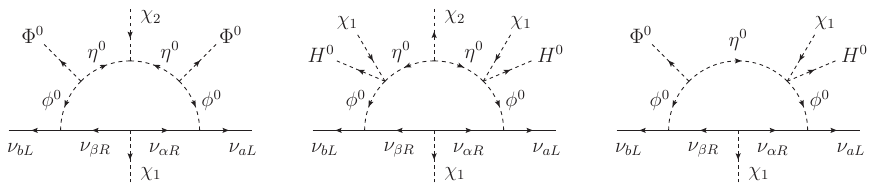}
\caption[]{\label{neumass}One-loop diagrams for radiative neutrino mass generation via the dark sector.}
\end{figure}

The active neutrinos remain massless at tree level. Their small masses are generated at one loop via the scotogenic mechanism, as illustrated in Fig.~\ref{neumass}. The left and right diagrams arise due to the presence of the scalar doublet $\Phi$ and are absent in Ref.~\cite{VanLoi:2023utt}. The relevant Yukawa interaction reads 
\be \mathcal{L} \supset h^\nu_{a\bet} \bar{l}_{aL} \ph \nu_{\bet R} + \mathrm{H.c.}\ee
In the mass basis, the one-loop diagrams are mediated by the fermions $N_\al$ ($\al=1,2$) and the scalar mass eigenstates $R_{1,2}$ and $I_{1,2}$. The interaction Lagrangian becomes 
\be
\mathcal{L} \supset \fr{1}{\sqrt2}\tilde{h}_{a\al}\bar{\nu}_{aL}N_{\al R}(c_{\theta_R}R_1+s_{\theta_R}R_2+ic_{\theta_I}I_1+is_{\theta_I}I_2)+\mathrm{H.c.},\ee
where $\tilde{h}_{a\al}=h^\nu_{a\bet}(V_N)_{\bet\al}$. Consequently, the active neutrino mass matrix is generated at one loop and takes the form
\be (m_\nu)_{ab} = \sum_{\al=1}^2\fr{\tilde{h}_{a\al}\tilde{h}_{b\al}M_\al}{32\pi^2}\left(c_{\theta_R}^2F(M_\al^2,m_{R_1}^2)-c_{\theta_I}^2F(M_\al^2,m_{I_1}^2)+s_{\theta_R}^2F(M_\al^2,m_{R_2}^2)-s_{\theta_I}^2F(M_\al^2,m_{I_2}^2)\right)\label{numdd} \ee
with $F(M^2,m^2)=m^2\ln(M^2/m^2)/(M^2-m^2)$. The neutrino mass vanishes when $m_{R_i}^2=m_{I_i}^2$ ($i=1,2$) and $s_{\theta_R}^2=s_{\theta_I}^2$, as occurs in the lepton-number-conserving limits.

Since only two right-handed neutrinos propagate in the loop, the resulting neutrino mass matrix has rank at most two. Consequently, one light neutrino remains massless at one loop for parameters consistent with neutrino oscillation data~\cite{McDonald:2016ixn, Kajita:2016cak,ParticleDataGroup:2026mpi}. Being a complex symmetric Majorana matrix, $m_\nu$ can be diagonalized as $V_\nu^\dagger m_\nu V_\nu^* = \mathrm{diag}(m_1,m_2,m_3)$, with one vanishing eigenvalue, e.g.\ $m_1=0$ for normal ordering. The central values of the oscillation parameters~\cite{ParticleDataGroup:2026mpi} then fix the sum of the neutrino masses to about $0.06$~eV ($0.10$~eV) and restrict the effective mass in neutrinoless double beta decay to $1.5$--$3.7$~meV ($18$--$49$~meV) for normal (inverted) ordering. The unitary matrix $V_\nu$ relates the gauge-basis fields $\nu_{aL}$ to the mass eigenstates $\nu_{iL}$ according to $\nu_{aL} = (V_\nu)_{ai} \nu_{iL}$. The Pontecorvo–Maki–Nakagawa–Sakata (PMNS) matrix is then given by $U = V_{e_L}^\dagger V_\nu$, where $V_{e_L}$ diagonalizes the charged-lepton mass matrix.

Lepton number is broken by the combined effects of $\ka_2$ and either $\ka_1$ or $\la'$, or by the simultaneous presence of $\ka_1$ and $\la'$. Writing Eq.~(\ref{numdd}) as \be(m_\nu)_{ab}=\sum_\al\tilde h_{a\al}\mathcal{F}_\al\tilde h_{b\al},\ee we obtain, at leading order in the scalar mixing,
\be
\mathcal{F}_\al\simeq\frac{M_\al}{32\pi^2}\left[B_R^2\mathcal{K}_\al(\Delta_R)-B_I^2\mathcal{K}_\al(\Delta_I)\right],
\label{numest}\ee
where $B_{R,I}=\mp\ka_1v_2/\sqrt2-\la'\La_1v_1/2$, $\Delta_{R,I}=M_\eta^2-M_\phi^2\pm\sqrt2\ka_2\La_2$, and $\mathcal{K}_\al(\Delta)=[f_\al(M_\phi^2+\Delta)-f_\al(M_\phi^2)-\Delta f'_\al(M_\phi^2)]/\Delta^2$ with $f_\al(x)=F(M_\al^2,x)$. For TeV-scale fermions and inert scalars, the observed neutrino mass scale can be accommodated with small Yukawa couplings, whose magnitudes depend on the scalar spectrum and the relative contributions of $\ka_1$, $\ka_2$ and $\la'$. For a given set of masses and mixing angles, the Yukawa couplings consistent with neutrino oscillation data can be expressed in the charged-lepton mass basis through the Casas--Ibarra parametrization~\cite{Casas:2001sr}, $\tilde h=U\hat m_\nu^{1/2}\mathcal{Q}\,\mathcal{F}^{-1/2}$, where $\hat m_\nu={\rm diag}(0,m_2,m_3)$ for normal ordering, $\mathcal{F}={\rm diag}(\mathcal{F}_1,\mathcal{F}_2)$, and $\mathcal{Q}$ is a complex $3\times2$ matrix satisfying $\mathcal{Q}^T\mathcal{Q}=\mathbf{1}_2$ and $\mathcal{Q}\mathcal{Q}^T={\rm diag}(0,1,1)$.

The couplings of the fermions to the neutral gauge bosons $Z_{1,2}$ are given in Appendix~\ref{app:gauge}. In the absence of gauge mixing, $Z_1$ has the SM couplings, whereas $Z_2$ couples to the fermions through their $X$ charges.

\section{\label{sec:collider}Collider constraints}

The scalar doublet $\Phi$ affects the collider phenomenology through its heavy components $H_2$, $\mathcal{A}$ and $\mathcal{H}_1^\pm$, through the tree-level $Z$--$Z_2$ mixing induced by its VEV, and through the coupling $\la$, which mixes the SM-like Higgs boson with the singlets. In addition, the model contains the light pseudoscalar $\mathcal{G}$ of Sect.~\ref{sec:goldstone}, which appears in the decays of $Z_2$ and of the heavy scalars and itself decays promptly into $b\bar s+s\bar b$ or $b\bar b$. The branching ratios below are obtained with \texttt{micrOMEGAs}/\texttt{CalcHEP} for the exact scalar mixing. They neglect $m_{\mathcal{G}}$, which for $m_{\mathcal{G}}\leq50$~GeV changes the partial widths of the TeV-scale parent particles by less than $1\%$.

\subsection{The new gauge boson $Z_2$}

At the LHC, $Z_2$ is produced in $q\bar q$ annihilation and can be searched for most efficiently as a dilepton resonance. Its couplings are determined by the $X$ charges, which are universal for leptons and for the first two quark generations but not for the third. For $\Lambda_1=\Lambda_2=\Lambda$ its mass is $m_{Z_2}\simeq12.8\,g_X\Lambda$, i.e. $8.1$~TeV for $g_X=0.09$ and $\Lambda=7$~TeV.

\begin{figure}[!htb]
\centering
\includegraphics{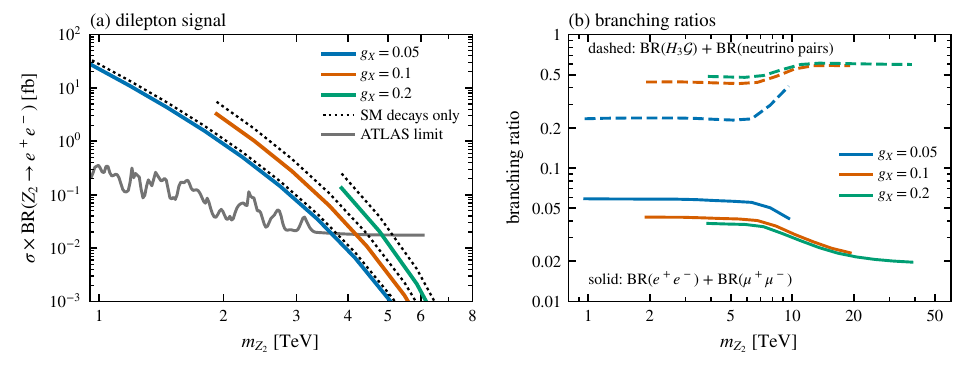}
\caption{\label{figC3}Production and decays of $Z_2$ for $\La_1=\La_2\geq1.5$~TeV and various values of $g_X$. The scalar couplings are $\la_3=\la_4=0.1$, $\la_{11}=0.05$ and $\la_{7,8,9,10}=10^{-3}$; the same values are used in Table~\ref{tab:BRZ2} and in Fig.~\ref{figC1}. (a) Leading-order $\sigma(pp\to Z_2)\times\mathrm{BR}(Z_2\to e^+e^-)$ at $\sqrt{s}=13.6$~TeV, including all open decay channels in the total width (solid) or only SM channels (black dotted), together with the observed ATLAS 95\% CL fiducial dielectron limit (gray) for $\Gamma/m=0.5\%$ and $165~\mathrm{fb}^{-1}$~\cite{ATLAS:2026nqc}. (b) Summed branching ratios for the $e^+e^-$ and $\mu^+\mu^-$ channels (solid), and for $H_3\mathcal{G}$ and active- or right-handed-neutrino pairs (dashed).}
\end{figure}

Compared with a $Z_2$ that decays only into SM particles, the dilepton rate is reduced by a factor of $1.2$--$2.0$ in the range of Fig.~\ref{figC3}(a), since several additional decay channels are kinematically allowed (Table~\ref{tab:BRZ2}). Among them, the dominant one is $Z_2\to H_3\mathcal{G}$. For small portal couplings the singlet-like scalars decay almost exclusively into $\mathcal{G}\mathcal{G}$, with branching ratios of $1.00$ for $H_3$ and $0.97$ for $H_4$ at the parameters of Table~\ref{tab:BRZ2} ($m_{H_3}=2.7$ and $m_{H_4}=3.5$~TeV), and each $\mathcal{G}$ is highly boosted and therefore appears as a single jet. Figure~\ref{figC3}(b) shows the dependence of the branching ratios on $m_{Z_2}$ and $g_X$.

\begin{table}[!htb]
\centering
\begin{tabular}{lc|lc}\hline
Channel & BR & Channel & BR \\\hline
$e^+e^-$, $\mu^+\mu^-$, $\tau^+\tau^-$ (each) & 0.019 & $H_3\,\mathcal{G}$ & 0.34 \\
$\nu\bar\nu$ (each flavor) & 0.011 & $\nu_{1R}\nu_{1R}$ & 0.060 \\
$u\bar u$, $c\bar c$ & 0.065 & $\nu_{3R}\nu_{3R}$ & 0.029 \\
$d\bar d$, $s\bar s$ & 0.077 & $H_2\,\mathcal{A}$ & 0.017 \\
$t\bar t$ & 0.086 & $\mathcal{H}_1^+\mathcal{H}_1^-$ & 0.017 \\
$b\bar b$ & 0.073 & $W^+W^-$, $Zh$ & $<0.004$ \\\hline
\end{tabular}
\caption{\label{tab:BRZ2}Branching ratios of $Z_2$ for $\Lambda_1=\Lambda_2=7$~TeV, $g_X=0.09$, $v_2=50$~GeV and $m_{H_2}=1.5$~TeV, which give $m_{Z_2}=8.1$~TeV and $\Gamma_{Z_2}/m_{Z_2}=8.6\times10^{-3}$. The invisible branching ratio, from the right-handed and active neutrinos, is about $0.12$.}
\end{table}

We use the ATLAS search with $165~\mathrm{fb}^{-1}$ at $\sqrt s=13.6$~TeV~\cite{ATLAS:2026nqc}, which provides limits on the fiducial cross section times branching ratio for pole masses of $0.59$--$6.1$~TeV and relative widths of up to $10\%$. The relative width of $Z_2$ grows from about $0.2\%$ at $g_X=0.05$ to $4\%$ at $g_X=0.2$, and we interpolate between the published limits accordingly. With the leading-order cross section from \texttt{CalcHEP} and the branching ratio into $e^+e^-$ including all channels of Table~\ref{tab:BRZ2}, the dielectron channel excludes (Fig.~\ref{figC3}(a))
\be m_{Z_2}<3.7,\ 4.2,\ 4.8~\mathrm{TeV}\hs\mathrm{for}\hs g_X=0.05,\ 0.1,\ 0.2,\label{Z2bound}\ee
which corresponds to $\Lambda<5.7$, $3.3$ and $1.9$~TeV, respectively. The NNLO QCD correction, a factor of about $1.25$, and the acceptance of the fiducial region are not included; each of them shifts the bounds by about $0.1$~TeV, in opposite directions. The combined $ee+\mu\mu$ limit of Ref.~\cite{ATLAS:2026nqc} would be somewhat stronger. The bounds also depend on the scalar spectrum. If $H_3$ is heavier than $Z_2$, which is possible for $\la_{3,4}$ of order one and small $g_X$, the decay into $H_3\mathcal{G}$ is closed. In the extreme case that $Z_2$ decays only into SM particles, the bounds become $m_{Z_2}>3.8$, $4.5$ and $5.2$~TeV. We use these stronger values in the DM analysis; for $Z_2$ masses above $6.1$~TeV and relative widths above $10\%$, which matter only for the largest $g_X$, the last published limits are used. For $g_X=0.2$ the one-loop stability of the vacuum requires $\la_{3,4}\gtrsim0.2$ instead of the value $0.1$ used in Fig.~\ref{figC3}, which changes the dilepton rate by only a few percent; the parameters of Table~\ref{tab:BRZ2} satisfy the stability condition.

In the DM analysis we require in addition $m_{Z_2}\geq4$~TeV. The LEP-II limits on four-lepton contact interactions are satisfied as well. Up to the kinetic mixing, $Z_2$ couples to the charged leptons in the same way as the gauge boson of $U(1)_{B-L}$, for which $m_{Z'}/g'>6.9$~TeV at 95\% CL~\cite{Heeck:2014zfa}, whereas here $m_{Z_2}/g_X\simeq2(16\La_1^2+25\La_2^2)^{1/2}$ is larger than $19$~TeV for all points that are allowed in Sect.~\ref{sec:DM}.

\subsection{Heavy doublet scalars $H_2$, $\mathcal{A}$, $\mathcal{H}_1^{\pm}$}

The masses of the doublet-like scalars are determined by the coupling $\la$,
\be m_{H_2}^2\simeq m_{\mathcal{A}}^2\simeq\frac{|\la|\Lambda_1\Lambda_2}{s_{2\theta_1}},\hs m_{\mathcal{H}_1^{\pm}}^2=\frac{|\la|\Lambda_1\Lambda_2-\la_6v_1v_2}{s_{2\theta_1}},\ee
so that the three states are nearly degenerate, with masses ranging from a few hundred GeV to many TeV depending on $\la$. Their couplings to fermions consist of two parts. On the one hand, the $H$ component couples to all fermions as in a type-I two-Higgs-doublet model, with strength $(m_f/v)\,t_{\theta_1}$ and $t_{\theta_1}=v_2/v_1$. On the other hand, the $\Phi$ component couples $b_R$ to the first two generations, with a strength proportional to $(m_b/v)\,V^*_{ti}V_{tb}/t_{\theta_1}$ for the neutral scalars ($i=d,s$) and to $(m_b/v)V_{\alpha b}/t_{\theta_1}$ for $\mathcal{H}_1^+\bar u_\alpha b$. The first part is flavor conserving and increases with $v_2$, whereas the second one increases as $1/v_2$ and gives rise to the scalar FCNCs of Sect.~\ref{sec:fcnc}.

\begin{figure}[!htb]
\centering
\includegraphics{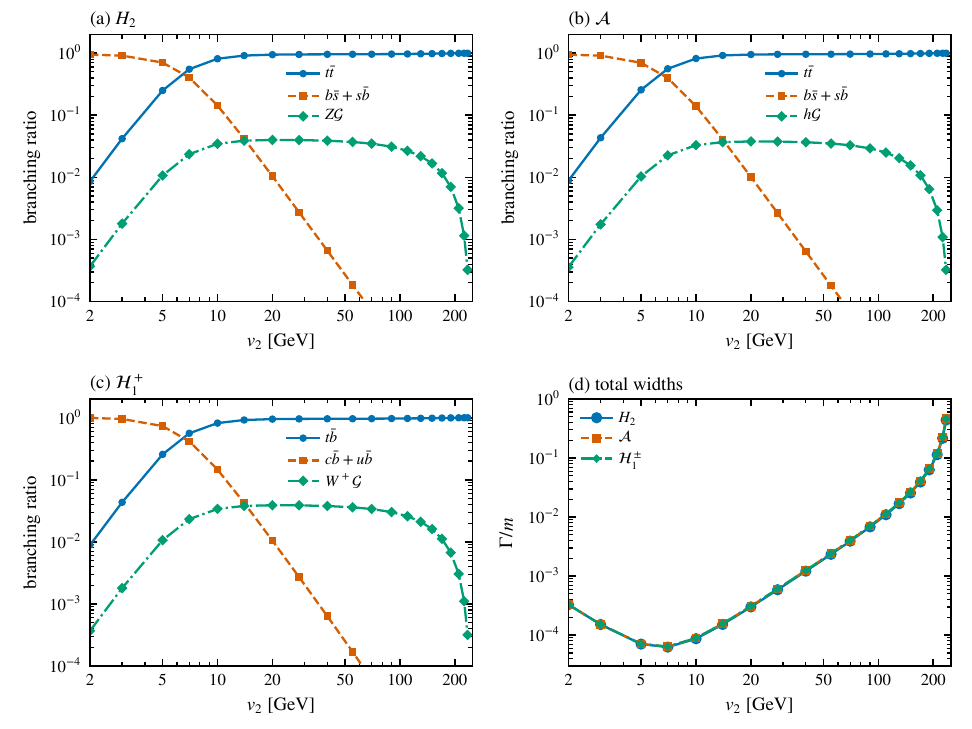}
\caption{\label{figC1}Branching ratios of (a) $H_2$, (b) $\mathcal{A}$ and (c) $\mathcal{H}_1^+$, and (d) the total widths, as functions of $v_2$ for $m_{H_2}=1.5$~TeV, $\Lambda_1=\Lambda_2=7$~TeV, $g_X=0.09$ and $\la_6=0.1$. Here $\mathcal{G}$ is the light pseudoscalar of Sect.~\ref{sec:goldstone}.}
\end{figure}

The decay pattern shown in Fig.~\ref{figC1} for $m_{H_2}=1.5$~TeV reflects this structure. For $v_2\gtrsim50$~GeV, the scalars decay almost exclusively into $t\bar t$ or $t\bar b$, and $\Gamma/m$ rises from about $2\times10^{-3}$ at $v_2=50$~GeV to $0.3$ at $v_2=230$~GeV. The flavor-changing modes $H_2,\mathcal{A}\to b\bar s+s\bar b$ and $\mathcal{H}_1^+\to c\bar b$ reach $14\%$ at $v_2=10$~GeV and dominate below about $7$~GeV. Additionally, the scalars can decay into $\mathcal{G}$ and an SM boson, namely $H_2\to Z\mathcal{G}$, $\mathcal{A}\to h\mathcal{G}$ and $\mathcal{H}_1^\pm\to W^\pm\mathcal{G}$, with branching ratios of $2$--$4\%$ for $v_2=10$--$150$~GeV. The corresponding signature is a $Z$, $h$ or $W$ boson recoiling against a jet that contains the $b\bar s$ or $b\bar b$ pair from $\mathcal{G}$, which has no counterpart in two-Higgs-doublet models without such a pseudoscalar.

The main production modes are gluon fusion for $H_2$ and $\mathcal{A}$ and associated production with a top quark for $\mathcal{H}_1^\pm$, both with rates proportional to $t_{\theta_1}^2$. The searches for $\mathcal{A}/H_2\to t\bar t$~\cite{ATLAS:2024vxm, CMS:2019pzc} and $\mathcal{H}_1^\pm\to t\bar b$~\cite{ATLAS:2021upq} are sensitive only for $t_{\theta_1}\gtrsim1$, i.e. $v_2\gtrsim170$~GeV, and for masses below about $1$~TeV. This region is already strongly constrained by $\bar B\to X_s\gamma$ (Sect.~\ref{sec:fcnc}) and is incompatible with a small kinetic mixing, $\delta_0\leq0.1$ (Sect.~\ref{sec:EW}), which for $g_X=0.09$ implies $v_2\leq77.5$~GeV. Therefore, direct searches for these scalars are currently less restrictive than the flavor and electroweak constraints.

\subsection{SM-like Higgs boson and singlet-like scalars}

The couplings of the SM-like Higgs boson $h$ are modified by its singlet admixture $Z_{h31}^2+Z_{h41}^2$, which reduces all of them by the same factor, and by its mixing with $H_2$. The latter is described by the angle $\theta_h$ between $h$ and the direction of the VEVs in the $(H,\Phi)$ plane, $Z_{h11}c_{\theta_1}+Z_{h21}s_{\theta_1}=(1-Z_{h31}^2-Z_{h41}^2)^{1/2}c_{\theta_h}$. The coupling modifiers for the weak gauge bosons and for the fermions that acquire their masses from $H$ are given by
\be \kappa_V=(1-Z_{h31}^2-Z_{h41}^2)^{1/2}c_{\theta_h},\hs \kappa_f=\frac{Z_{h11}}{c_{\theta_1}}=(1-Z_{h31}^2-Z_{h41}^2)^{1/2}\left(c_{\theta_h}+t_{\theta_1}s_{\theta_h}\right),\label{kappaVf}\ee
as in a type-I two-Higgs-doublet model with $\cot\beta\to t_{\theta_1}$.

For large $v_2$ and light $H_2$, the mixing with $H_2$ dominates and changes mainly the fermion couplings, whereas for heavy $H_2$ the singlet admixture dominates and lowers $\kappa_V$ and $\kappa_f$ together by half of its value. Experimentally, the couplings are measured with a precision of a few percent~\cite{ATLAS:2022vkf, CMS:2022dwd}; the latest ATLAS combination gives $\kappa_V=1.002^{+0.027}_{-0.026}$ and $\kappa_F=0.945^{+0.043}_{-0.041}$ with a correlation of $40\%$~\cite{ATLAS:2026pdi}. For $\la_2\leq0.2$, the resulting lower limit on $m_{H_2}$ is relevant only for $v_2\gtrsim200$~GeV, far above the region $v_2\leq77.5$~GeV allowed for $g_X=0.09$. Values of $v_2$ above $200$~GeV are in any case excluded by $\bar B\to X_s\gamma$ unless $\Lambda_1\gtrsim21$, $15$ and $12$~TeV for $\Lambda_2/\Lambda_1=0.5$, $1$ and $1.5$, respectively, with $|\la|=0.005$. For the singlet admixture, we require $Z_{h31}^2+Z_{h41}^2\leq0.1$ in our scans, whereas direct detection excludes almost all points with an admixture above $10^{-3}$ (Sect.~\ref{sec:DM}). In the allowed region, $\kappa_V$ and $\kappa_f$ differ from unity by at most $0.2\%$ and $2.3\%$, respectively.

The decay $h\to\mathcal{G}\mathcal{G}$ is discussed in Sect.~\ref{sec:goldstone}. The SM-like Higgs couplings in this framework are analyzed in more detail in Ref.~\cite{VanLoi:2026xfq}.

The singlet-like scalars $H_{3,4}$ are produced only through their mixing with $h$, and for admixtures below $10^{-3}$ the rates are far too small for current searches.

\subsection{Inert scalars}

The $\mathbb{Z}_2$-odd scalars $R_{1,2}$, $I_{1,2}$ and $\mathcal{H}_2^\pm$ can be produced in pairs via the Drell--Yan process and yield signatures with visible particles and missing energy, as in Ref.~\cite{VanLoi:2023utt}. In the allowed region of Sect.~\ref{sec:DM}, the doublet-like states are heavier than about $0.85$~TeV, beyond the reach of current slepton-like searches.

\section{\label{sec:EW}Electroweak precision constraints}

Because $\Phi$ carries both hypercharge and $X$ charge, its VEV $v_2$ mixes the SM $Z$ boson with the $U(1)_X$ gauge boson. In addition, the kinetic mixing $\delta$ contributes to the same entry of the mass matrix with the opposite sign. Using the results of Sect.~\ref{sec:gauge}, the tree-level shifts of the $\rho$ parameter and of the $Z_1$ mass are given by
\be \Delta\rho=\frac{x_Z}{1-x_Z},\hs m_{Z_1}^2=m_Z^2(1-x_Z),\hs x_Z=\frac{g_Y^2v^2(\delta-\delta_0)^2}{4m_{Z_2}^2},\label{EWrho}\ee
with $m_{Z_2}^2=4g_X^2z^2(16\Lambda_1^2+25\Lambda_2^2)$, $z=1$ and $v=246$~GeV. The couplings of $Z_1$ to fermions are modified as given in Appendix~\ref{app:gauge}. All these effects vanish for $\delta=\delta_0$.

We compare $\Delta\rho$ with $\rho_0=1.00031\pm0.00019$, and the shift of the $Z$ width, computed at tree level from the modified $Z_1$ couplings, with the difference between $\Gamma_Z^{\rm exp}=2.4955\pm0.0023$~GeV and $\Gamma_Z^{\rm SM}=2.4945\pm0.0006$~GeV~\cite{ParticleDataGroup:2026mpi}, both at $2\sigma$. For $\Lambda_1=\Lambda_2=5$~TeV and $g_X=0.09$, both constraints are satisfied for all $0\leq v_2\leq v$ and $0\leq\delta\leq0.3$. The largest deviations, reached for $\delta=0$ and $v_2\to v$, are $\Delta\rho=5.9\times10^{-5}$ and $|\Delta\Gamma_Z|< 0.2$~MeV, to be compared with the $2\sigma$ limit $\Delta\rho\leq6.9\times10^{-4}$ and the MeV-size uncertainty of $\Gamma_Z$. More generally, the $\rho$ parameter requires only
\be m_{Z_2}\geq1.7~\mathrm{TeV}\times|\delta-\delta_0|.\ee
Since $|\delta-\delta_0|\lesssim1$ for $g_X=0.09$, $\delta\leq0.3$ and all $v_2\leq v$, the electroweak precision data are less restrictive than the LHC and flavor constraints and do not require $\delta=\delta_0$.

Nevertheless, we adopt the choice $\delta=\delta_0$ in the rest of this work, because it removes the tree-level mixing for any $m_{Z_2}$ and leaves the $Z_1$ couplings at their SM values. Furthermore, we require $\delta\leq0.1$. The kinetic mixing is a free parameter, but if it is generated by loops of fields charged under both groups it is of order $g_Yg_X/(16\pi^2)$ times a logarithm, well below $0.1$, and a much larger value would have to be tuned against the mass mixing. The condition $\delta\leq0.1$ translates into $v_2\leq77.5\,(0.09/g_X)^{1/2}$~GeV, the dashed line in Fig.~\ref{FCNC}.

Beyond tree level, the doublets $\Phi$ and $\phi$ contribute to $S$, $T$ and $U$ at one loop, but these contributions are small when the components of each doublet are nearly degenerate. For $\Phi$ the splitting is $m^2_{\mathcal{H}^{\pm}_1}-m^2_{H_2}\simeq-\la_6v^2/2$, which gives $T\simeq2\times10^{-4}$ for $m_{H_2}=0.5$~TeV and less for heavier scalars, to be compared with the fit value $T=0.021\pm0.055$~\cite{ParticleDataGroup:2026mpi}. For the inert doublet, $m_{R_1}\simeq m_{I_1}$ up to terms suppressed by $v^2/\La^2$, and $m^2_{\mathcal{H}_2^\pm}-m^2_{R_1}\simeq(\la_{23}v_1^2+\la_{24}v_2^2)/2$ up to the contribution of the $R_1$--$R_2$ mixing, which is of the same order in $v$. We require its contribution to $T$ to lie within the $2\sigma$ range; in the viable region of the dark-matter analysis it does not exceed $0.01$ in the 2F and $0.06$ in the FS scenario.

\section{\label{sec:fcnc}FCNC\lowercase{s}}
In the present model, because the third quark family transforms differently from the first two under the gauge charge $X$, tree-level FCNCs arise, mediated by the new gauge boson $Z_2$.\footnote{There also exist FCNCs mediated by $Z_1$, originating from the $Z$--$\hat{C}$ mixing. However, their contributions are negligible compared to those of $Z_2$ and are therefore ignored.} In addition, the presence of the extra Higgs doublet $\Phi$ leads to further FCNCs mediated by the neutral scalars $H_2$ and $\mathcal{A}$.

Neglecting the $Z$--$\hat C$ mixing and working at leading order in $\delta$, the FCNCs mediated by the new gauge boson $Z_2$ are given by~\cite{VanLoi:2023utt}
\be \mathcal{L}_{\mathrm{FCNC}}^{\mathrm{gauge}}= \bar{q}_{iL}[\Ga^{Z_2}_L]_{ij}\ga^\mu q_{jL} Z_{2\mu} + (L\rightarrow R)\ee 
for $i\neq j$. Here, $q_i$ denotes the mass eigenstates of either the up-type quarks, $u_i=(u,c,t)$, or the down-type quarks, $d_i=(d,s,b)$, and 
\be[\Ga^{Z_2}_L]_{ij}=2zg_X [V^*_{q_L}]_{3i}[V_{q_L}]_{3j} \label{GaZij}.\ee  
For the FCNCs mediated by the neutral scalars, after expressing both $H$ and $\Phi$ in terms of the physical fields $h$, $H_2$ and $\mathcal{A}$, and substituting them into the Yukawa interactions in Eq.~(\ref{yu2}), we obtain \cite{Duy:2024txy}
\be \mathcal{L}_{\mathrm{FCNC}}^{\mathrm{scalar}}=\bar{q}_{iL}\Gamma^q_{ij} q_{jR} H_2 \pm i\bar{q}_{iL}\Gamma^q_{ij} q_{jR} \mathcal{A} + \mathrm{H.c.},\ee 
where the $-$ sign applies to up-type quarks and the $+$ sign to down-type quarks, and
\bea \Gamma^d_{ij} &=& \frac{g}{m_Ws_{2\theta_1}}\sum_{\bet=1}^2\sum_{k=1}^3 (V_{d_L}^*)_{\bet i}(V_{d_L})_{\bet k}m_{d_k}(V_{d_R}^*)_{3k}(V_{d_R})_{3j},\label{GaSij}\\
\Gamma^u_{ij} &=& \frac{g}{m_Ws_{2\theta_1}}\sum_{\bet=1}^2\sum_{k=1}^3 (V_{u_L}^*)_{3i}(V_{u_L})_{3k}m_{u_k}(V_{u_R}^*)_{\bet k}(V_{u_R})_{\bet j} \label{GaSuij}.
\eea
The additional doublet $\Phi$ also brings the charged scalar $\mathcal{H}_1^{\pm}$, whose couplings to the quarks are given in Appendix~\ref{app:flavor}.

For $V_{d_R}$ of Eq.~(\ref{VdRpred}), the couplings that govern kaon mixing are
\be [\Ga^{Z_2}_L]_{sd}=2zg_X\lambda_t,\hs [\Ga^{Z_2}_R]_{sd}\simeq2zg_X\lambda_t\,\frac{m_dm_s}{m_b^2},\hs \Gamma^d_{sd}\Gamma^{d*}_{ds}\simeq\Big(\frac{g\,m_b}{m_Ws_{2\theta_1}}\Big)^2\lambda_t^2\,\frac{m_dm_s}{m_b^2},\label{eq:sdpred}\ee
with $\lambda_t=V^*_{ts}V_{td}$. For $V_{d_R}=V_{\rm CKM}$, which we use for comparison below, the factor $m_dm_s/m_b^2\simeq2\times10^{-5}$ is absent.

These flavor-changing interactions contribute at tree level to $B_q$ and $K$ meson mixing and to $B_s\to\mu^+\mu^-$, and at one loop to $\bar B\to X_s\gamma$. The effective Hamiltonians, the Wilson coefficients with their QCD evolution and the hadronic inputs are collected in Appendix~\ref{app:flavor}. For each observable, we require the ratio of the prediction in the present model to that in the SM to lie in the range given in Table~\ref{tab:flavor}, which is obtained at $2\sigma$ by adding the relative experimental and theoretical uncertainties in quadrature. The range for $\Delta M_K$ leaves room for the long-distance contributions~\cite{Buras:2013ooa}; this constraint is never relevant in the present model.

\begin{table}[!htb]
\centering
\begin{tabular}{l|ccc}
\hline\hline
Observable & Experiment~\cite{ParticleDataGroup:2026mpi} & SM prediction & Allowed ratio\\
\hline
$\Delta M_{B_s}$ [ps$^{-1}$] & $17.766(6)$ & $18.23(63)$~\cite{Albrecht:2024oyn} & $[0.907,\,1.042]$\\
$\Delta M_{B_d}$ [ps$^{-1}$] & $0.5068(19)$ & $0.535(21)$~\cite{Albrecht:2024oyn} & $[0.873,\,1.022]$\\
$|\varepsilon_K|$ & $2.229(12)\times10^{-3}$ & $2.16(18)\times10^{-3}$~\cite{Brod:2019rzc} & $[0.860,\,1.204]$\\
$\Delta M_K$ & -- & -- & $[0.75,\,1.25]$\\
$\mathrm{BR}(B_s\to\mu^+\mu^-)$ & $3.34(27)\times10^{-9}$ & $3.64(12)\times10^{-9}$~\cite{Czaja:2024the} & $[0.757,\,1.078]$\\
$\mathrm{BR}(\bar B\to X_s\gamma)$, $E_\gamma>1.6$~GeV & $3.49(19)\times10^{-4}$ & $3.54(14)\times10^{-4}$~\cite{Misiak:2026sqy} & $[0.853,\,1.119]$\\
\hline\hline
\end{tabular}
\caption{\label{tab:flavor}Flavor observables and the allowed ranges for the ratio of the prediction including new physics to the SM prediction.}
\end{table}

For $V_{d_R}=V_{\rm CKM}$, $\varepsilon_K$ is much more sensitive to the new contributions than $\Delta M_{B_{s,d}}$, because the matrix elements of the left--right operators are strongly enhanced in the kaon system and because the scalar couplings of the kaon carry the same CKM factor as the SM amplitude, whereas those of the $B_q$ mesons contain an additional $|V_{ts}|^2\simeq1.7\times10^{-3}$. For the predicted $V_{d_R}$ this enhancement is removed by the factor $m_dm_s/m_b^2$ in Eq.~(\ref{eq:sdpred}).

For the numerical analysis we use $V_{d_L}=V_{\rm CKM}$, $V_{u_L}=1$ and $V_{d_R}\simeq1$ with the small entries of Eq.~(\ref{VdRpred}), as derived in Sect.~\ref{sec:fermion}. We further assume small couplings $h^u_{3\bet}$, i.e. $V_{u_R}=1$, so that FCNCs occur only for down-type quarks, and set $V_{e_R}=V_{e_L}=1$ for the leptons. The comparison case $V_{d_R}=V_{\rm CKM}$ requires $|(M_d)_{32}|\simeq m_b|V_{ts}|\simeq0.12$~GeV, more than two orders of magnitude above the largest loop-induced value, and thus cannot be realized in the renormalizable model. Nevertheless, it becomes possible if operators of dimension six such as $\bar q_{3L}Hd_{\bet R}\chi_1\chi_2^*$ contribute to $M_d$, as in the original construction~\cite{VanLoi:2023utt}. Since these operators contain $H$ and not $\Phi$, Eq.~(\ref{GaSij}) remains valid.

\begin{figure}[!htbp]
\centering
\includegraphics{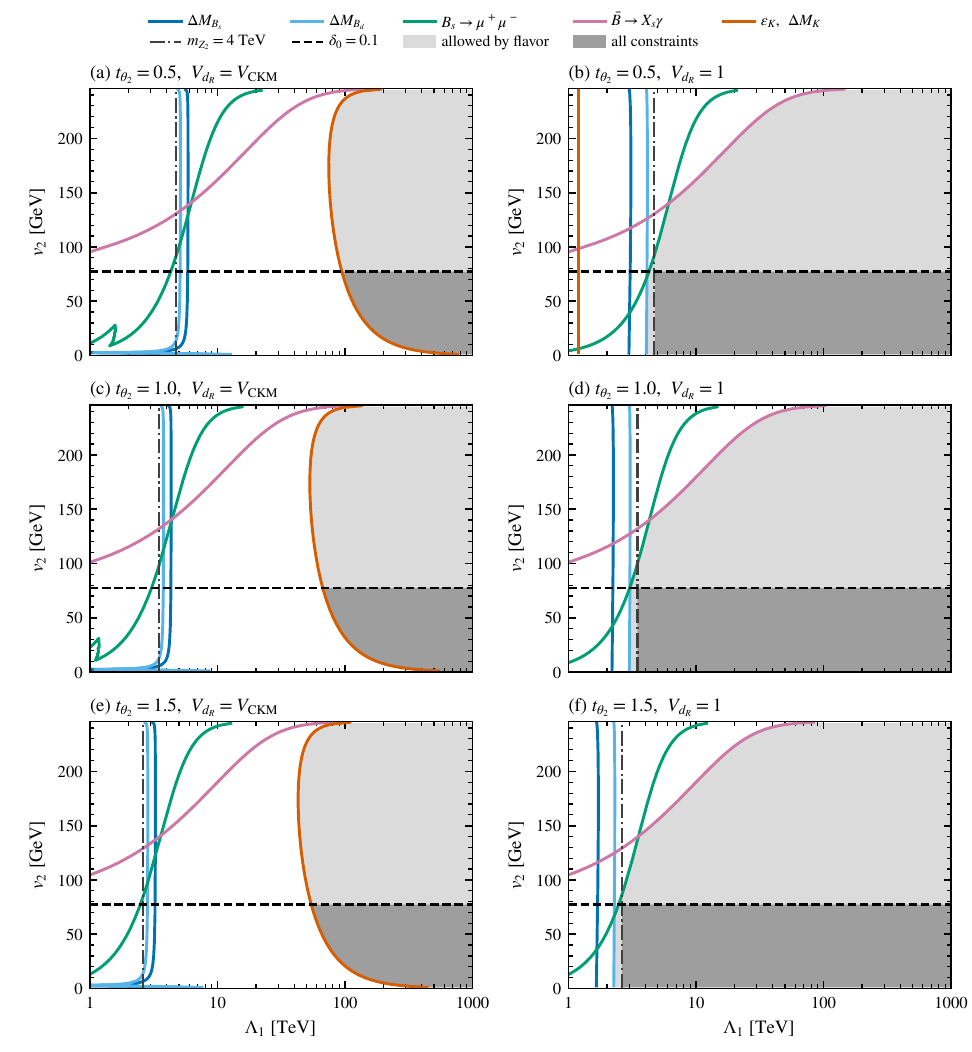}
\caption{\label{FCNC} Regions of the $(\La_1,v_2)$ plane allowed at $2\sigma$ by the flavor observables for $t_{\theta_2}=\La_2/\La_1=0.5$, $1.0$ and $1.5$ (top to bottom), with $g_X=0.09$, $\la=-0.005$ and $\la_6=0.1$. Left column: comparison case $V_{d_R}=V_{\rm CKM}$; right column: $V_{d_R}=1$; in both $V_{d_L}=V_{\rm CKM}$ and $V_{u_L}=V_{u_R}=1$. The colored lines bound the region allowed by each observable alone and connected to large $\La_1$. Light gray: allowed by all flavor observables together; dark gray: in addition $m_{Z_2}\ge4$~TeV and $\delta\le0.1$, where $\delta=\delta_0$ reaches $0.1$ at $v_2=77.5$~GeV. The exchange of $\mathcal{G}$ is not included.}
\end{figure}

The allowed regions in the $(\La_1,v_2)$ plane for both cases are presented in Fig.~\ref{FCNC}. The flavor bounds are independent of $g_X$, which cancels in the $Z_2$ contribution and does not enter the scalar contributions; only the lines $m_{Z_2}=4$~TeV and $\delta=0.1$ move with $g_X$, as $\La_1\propto1/g_X$ and $v_2\propto g_X^{-1/2}$. The small entries of Eq.~(\ref{VdRpred}) and the small flavor-changing couplings of $h$, which are neglected in the figure, leave the gray regions practically unchanged. The three numbers quoted below always refer to $t_{\theta_2}=0.5$, $1$ and $1.5$.

Large values of $v_2$ are excluded by $B_s\to\mu^+\mu^-$ and $\bar B\to X_s\gamma$, with almost the same boundaries in both cases. At $\La_1=5$~TeV, $B_s\to\mu^+\mu^-$ restricts $v_2$ to about $100$, $170$ and $200$~GeV, and $\bar B\to X_s\gamma$ requires $v_2\lesssim133$, $146$ and $155$~GeV. The narrow spike of the $B_s\to\mu^+\mu^-$ line in Figs.~\ref{FCNC}(a) and~\ref{FCNC}(c) corresponds to a second solution with large scalar amplitudes, which is excluded by the other observables.

For the predicted $V_{d_R}\simeq1$, the left--right operators are strongly suppressed, and the new-physics effect in the $B$-meson systems comes essentially from $Z_2$ exchange between left-handed quarks. This contribution has the same CKM factor as the SM amplitude and increases both $\Delta M_{B_s}$ and $\Delta M_{B_d}$. The more stringent bound comes from $\Delta M_{B_d}$ and amounts to $\La_1\gtrsim4.1$, $3.0$ and $2.3$~TeV, almost independently of $v_2$. The exchange of the light pseudoscalar $\mathcal{G}$, which is not included here, changes these values and is added in Sect.~\ref{sec:Gpheno}. For $v_2\leq77.5$~GeV and $g_X=0.09$, all flavor constraints of Fig.~\ref{FCNC} are weaker than the requirement $m_{Z_2}\geq4$~TeV, i.e. $\La_1\geq4.7$, $3.5$ and $2.6$~TeV. For $V_{d_R}=1$, $\varepsilon_K$ requires only $\La_1\geq1.20$, $0.89$ and $0.67$~TeV, so that its line is visible only in Fig.~\ref{FCNC}(b). With the small entries of Eq.~(\ref{VdRpred}) it becomes relevant for small $v_2$ and small $|\la|$, since the scalar contribution scales as $1/(|\la|\,t_{\theta_2}\,s_{2\theta_1}\La_1^2)$: the bound remains below about $1.2$~TeV for $|\la|=0.005$ and $v_2\gtrsim5$~GeV, but reaches about $17$, $12$ and $10$~TeV for $|\la|=10^{-4}$ and $v_2=2$~GeV.

In contrast, the allowed region in the comparison case $V_{d_R}=V_{\rm CKM}$ is entirely determined by the $\varepsilon_K$ constraint, which for the parameters of Fig.~\ref{FCNC} requires at least $\La_1\simeq75$, $53$ and $43$~TeV, mainly due to the exchange of $H_2$ and $\mathcal{A}$. A larger $|\la|$ makes the scalars heavier and relaxes the bound. Nevertheless, it cannot fall below the limit from $Z_2$ exchange alone, $\La_1\geq23.7$, $17.4$ and $13.1$~TeV, which corresponds to $(16\La_1^2+25\La_2^2)^{1/2}\geq112$~TeV for any ratio of the VEVs and also applies to the model without $\Phi$. In the DM analysis of Sect.~\ref{sec:DM}, the flavor constraints are evaluated for each set of parameters, including the entries of Eq.~(\ref{VdRpred}) and the exchange of $\mathcal{G}$.

Since the $X$ charges of the leptons are vector-like and flavor universal, $Z_2$ exchange also shifts the coefficient $C_9$ of $b\to s\ell^+\ell^-$ equally for all lepton flavors, by $C_9^{\rm NP}\simeq-(4.9~\mathrm{TeV})^2(1-3v_2^2/v^2)/(16\La_1^2+25\La_2^2)$ for $\delta=\delta_0$ (Appendix~\ref{app:flavor}). Values down to $-0.24$ occur in the allowed region of Sect.~\ref{sec:DM}, where the exchange of $\mathcal{G}$ compensates part of the shift of $\Delta M_{B_d}$. A recent global fit prefers a negative shift, $C_9^{\rm NP}=-0.54\pm0.14$ for $10\%$ power corrections and without the $q^2$ bins close to the $J/\psi$, with a significance that decreases for larger hadronic uncertainties~\cite{Hurth:2025vfx}. The model thus shifts $C_9$ in the preferred direction, but not by the full amount, and we do not use $b\to s\ell^+\ell^-$ as a constraint. The rates of $B\to K^{(*)}\nu\bar\nu$ and $K\to\pi\nu\bar\nu$ change by at most a few percent.

\section{\label{sec:goldstone}The accidental Goldstone boson and its mass}

\subsection{\label{sec:Gcoup}The state $\mathcal{G}$ and its couplings to fermions}

The state $\mathcal{G}$ and its couplings can be obtained directly from the CP-odd mass matrix~(\ref{MA2}). The four neutral CP-odd fields correspond to the phases of $H$, $\Phi$, $\chi_1$ and $\chi_2$, which appear in the potential~(\ref{poten}) only through the term $\la H^\dagger\Phi\chi_1\chi_2^*$. Therefore,
\be M_A^2=-\frac{\la}{2}\,v_1v_2\La_1\La_2\;m\,m^T,\hs m^T=\left(\frac{1}{v_1},\,-\frac{1}{v_2},\,-\frac{1}{\La_1},\,\frac{1}{\La_2}\right).\label{MArank}\ee
A state $\sum_ia_iA_i$ is massless if $m^Ta=0$, that is, if
\be \frac{a_2}{v_2}-\frac{a_1}{v_1}=\frac{a_4}{\La_2}-\frac{a_3}{\La_1}.\label{Gzero}\ee
Among the three independent solutions, two correspond to the Goldstone bosons absorbed by $Z_1$ and $Z_2$. They are combinations of $(v_1,v_2,0,0)$ and $(0,2v_2,8\La_1,10\La_2)$, the directions in which hypercharge and $X$ shift the fields $A_i$. The third state, orthogonal to both, is
\be \mathcal{G}=\sum_{i=1}^4a_iA_i,\hs a_3\simeq\frac{5\La_2}{\sqrt{16\La_1^2+25\La_2^2}},\hs a_4\simeq-\frac{4\La_1}{\sqrt{16\La_1^2+25\La_2^2}},\label{Gdef}\ee
for $v\ll\La_{1,2}$, as in Sect.~\ref{sec:model}. For these values, the right-hand side of Eq.~(\ref{Gzero}) does not vanish, so that $a_1$ and $a_2$, which are suppressed by $v/\La_{1,2}$, cannot both be zero.

The components $a_1$ and $a_2$ are responsible for the couplings of $\mathcal{G}$ to charged fermions. To derive these couplings for down-type quarks, we write the mass matrix as $M_d=M_H+M_\Phi$, where $M_H$ and $M_\Phi$ arise from $H$ and $\Phi$, respectively. Substituting $A_i=a_i\mathcal{G}+\cdots$ into Eq.~(\ref{yu2}), we obtain the coupling matrix defined by $\mathcal{L}\supset-\mathcal{G}\bar d_L g_{\mathcal{G}}^d d_R+\mathrm{H.c.}$,
\be g_{\mathcal{G}}^d=i\left(\frac{a_1}{v_1}M_H+\frac{a_2}{v_2}M_\Phi\right)=i\left[\frac{a_1}{v_1}M_d+\left(\frac{a_2}{v_2}-\frac{a_1}{v_1}\right)M_\Phi\right].\label{Gmat}\ee
It is evident that the first term is diagonal in the mass basis, whereas the second one is not. Its coefficient is the left-hand side of Eq.~(\ref{Gzero}) and defines the decay constant of $\mathcal{G}$,
\be \frac{1}{f_{\mathcal{G}}}\equiv\left|\frac{a_2}{v_2}-\frac{a_1}{v_1}\right|=\left|\frac{a_4}{\La_2}-\frac{a_3}{\La_1}\right|\simeq\frac{4\La_1^2+5\La_2^2}{\La_1\La_2\sqrt{16\La_1^2+25\La_2^2}}.\label{Gcharge}\ee
In the mass basis we find for $i=1,2$ and $j\neq i$ (Appendix~\ref{app:G})
\be |g_{\mathcal{G}\bar d_{iL}d_{jR}}|=\frac{m_{d_j}}{f_{\mathcal{G}}}\,|V_{ti}^*V_{tj}|,\hs |g_{\mathcal{G}\ell\ell}|=\frac{v_2^2}{v^2}\,\frac{m_\ell}{f_{\mathcal{G}}}.\label{Gff}\ee

Although $a_2$ is proportional to $v_2$, the Yukawa couplings of $\Phi$ are proportional to $1/v_2$, and $v_2$ cancels in the couplings to $\bar sb$ and $\bar db$. Remarkably, the same couplings arise even in the absence of $\Phi$. In the original construction~\cite{VanLoi:2023utt} the quark mixing is due to operators of the type $\bar q_{\al L}Hd_{3R}\chi_1^*\chi_2$, and the phase of $\chi_1^*\chi_2$ contains $\mathcal{G}$ with the coefficient $a_4/\La_2-a_3/\La_1$, so that Eq.~(\ref{Gff}) is recovered for $\bar d_{iL}b_R$. These couplings were not considered in Ref.~\cite{VanLoi:2023utt}. Similar couplings are known for the axions of gauged flavor symmetries~\cite{Bonnefoy:2019lsn, Babu:2026axion}, for Froggatt--Nielsen axion-like particles~\cite{Greljo:2024evt}, and for flavor-dependent global symmetries in general~\cite{Sun:2021jpw}. The charges of the accidental global symmetry, denoted by $U(1)_G$ in the following, are given in Appendix~\ref{app:G}.

\subsection{\label{sec:Glimits}Limits on a massless $\mathcal{G}$}

If $\mathcal{G}$ were massless, it would be emitted in $B^+\to K^+\mathcal{G}$ and $K^+\to\pi^+\mathcal{G}$ and escape detection. The searches for such decays require $F^V_{sb}>3.3\times10^8$~GeV and $F^V_{ds}>6.8\times10^{11}$~GeV~\cite{MartinCamalich:2020dfe, NA62:2021zjw} for the decay constants $F^V_{ij}=2f_{\mathcal{G}}/|V_{ti}^*V_{tj}|$, which follow from the couplings~(\ref{Gff}) or, equivalently, from the derivative interaction $(\pa_\mu\mathcal{G}/f_{\mathcal{G}})\,V_{ti}^*V_{tj}\,\bar d_i\ga^\mu P_Ld_j$. Note that the coupling to $\bar sd$ is proportional to $m_s$ and originates from the small entry $(V_{d_R})_{32}$ of Eq.~(\ref{VdRpred}). For $\La_1=\La_2$ the two decays imply $\La_1>9.5\times10^6$~GeV and $\La_1>1.7\times10^8$~GeV, respectively, and ratios $\La_2/\La_1$ between $0.5$ and $1.5$ change these numbers by less than a factor of two. For $\La_2\ll\La_1$ one has $f_{\mathcal{G}}\simeq\La_2$, and the bounds apply to $\La_2$ alone. In contrast, the relic abundance of $\nu_{3R}$ requires $\La_2$ below about $10$~TeV (Sect.~\ref{sec:DM}), about three orders of magnitude lower.

The brightness of the tip of the red-giant branch requires $|g_{\mathcal{G}ee}|<1.3\times10^{-13}$~\cite{Capozzi:2020cbu}, which for $\La_{1,2}\simeq4$~TeV would leave only $v_2\lesssim0.2$~GeV. Consequently, a massless $\mathcal{G}$ is excluded for the breaking scales of interest, and an explicit breaking of $U(1)_G$ is required.

\subsection{\label{sec:Gmass}Mass from a dimension-nine operator}

The mass of $\mathcal{G}$ cannot be generated by renormalizable interactions. The charges $8z$ and $10z$ of $\chi_1$ and $\chi_2$ are fixed by the Majorana masses of the right-handed neutrinos, and within the scalar field content of the present model no alternative $X$-charge assignment consistent with the required Yukawa interactions and the residual discrete symmetry allows for a renormalizable term that explicitly breaks $U(1)_G$. This also holds for $X(\Phi)=-2z$ and for any other odd multiple of $z$ assigned to $X(\eta)$. Moreover, QCD effects do not generate a mass for $\mathcal{G}$, since $U(1)_G$ has no color anomaly.

In contrast, higher-dimensional operators explicitly break $U(1)_G$, as is known for the majoron with gauged $B-L$~\cite{Rothstein:1992rh} and for other models with two singlets~\cite{Choudhury:2020cpm}. In our case the charges of $\chi_1$ and $\chi_2$ are in the ratio $4:5$, and the leading scalar operator is
\be \Delta V=-\frac{c}{M^5}\,\chi_1^5\chi_2^{*4}+\mathrm{H.c.},\label{DeltaV}\ee
where $M$ is the scale of new physics and $c>0$ by a choice of phase. This term, which is not part of the potential~(\ref{poten}), gives
\be m_{\mathcal{G}}^2=\frac{c\,\La_1^3\La_2^2\,(16\La_1^2+25\La_2^2)}{8\sqrt2\,M^5},\label{mG}\ee
up to corrections of order $v^2/\La^2$, while $G_{Z_1}$ and $G_{Z_2}$ stay massless. The massive state $\mathcal{G}$ acquires a small admixture of $\mathcal{A}$, which increases its flavor-changing couplings by a relative amount of order $m_{\mathcal{G}}^2/m_{\mathcal{A}}^2$, about $1\%$ or less for $m_{\mathcal{G}}=30$~GeV. For $c=1$ and $\La_1=\La_2=4$~TeV, a mass of $30$~GeV corresponds to $M\simeq37$~TeV. As Eq.~(\ref{mG}) contains only the charges and VEVs of $\chi_{1,2}$, it also holds for the model without $\Phi$~\cite{VanLoi:2023utt}. The rest of the scalar spectrum hardly changes (Appendix~\ref{app:op}), and there are no stable domain walls, because all minima of the potential are related by gauge transformations.

Here, we have to assume that the new physics at the scale $M$ couples only to the scalars. Otherwise, it could generate four-quark operators that are excluded by kaon mixing, operators that let $\nu_{3R}$ decay, or operators that spoil the prediction~(\ref{VdRpred}). The most important operator of the last type is
\be \frac{c_6}{M^2}\,\bar q_{3L}Hd_{\bet R}\chi_1\chi_2^*+\mathrm{H.c.},\hs |(M_d)_{3\bet}|=|c_6|\,\frac{v_1\La_1\La_2}{2\sqrt2M^2}.\label{dim6}\ee
For $\La_1=\La_2=4$~TeV and $M=37$~TeV, the contribution to the mass matrix is about $|c_6|\times1$~GeV, and the flavor constraints of Sect.~\ref{sec:fcnc} require $|c_6|$ to be at most of order $10^{-3}$ if both entries $\bet=1,2$ are of similar size. However, if the new physics couples only to the scalars, this operator is not generated at tree level. Loop contributions are suppressed by the light quark masses in addition to the loop factor, in the same way as the entries discussed in Sect.~\ref{sec:fermion}, so that a small $c_6$ is technically natural and the prediction for $V_{d_R}$ is preserved. The same assumption also prevents the tree-level generation of a gauge-invariant dimension-five Weinberg operator involving both $H$ and $\Phi$, thereby preserving the radiative origin of active neutrino masses. A simple example of such new physics is given in Appendix~\ref{app:op}. In the following, we treat $m_{\mathcal{G}}$ as a free parameter.

\subsection{\label{sec:Gpheno}Phenomenology of the massive $\mathcal{G}$}

If $\mathcal{G}$ is heavier than the $B$ meson, it is no longer constrained by meson decays and stars. In this case, it decays predominantly into $b\bar s+s\bar b$ and, for $v_2\gtrsim50$~GeV, with a similar or larger rate into $b\bar b$. Since the lifetime is below $10^{-15}$~s for $m_{\mathcal{G}}=30$~GeV, the decay is prompt and $\mathcal{G}$ does not contribute to dark radiation.

Tree-level exchange of $\mathcal{G}$ also contributes to $B$-meson mixing,
\be \mathcal{H}_{\rm eff}\supset-\frac{(g_{\mathcal{G}\bar d_{iL}b_R})^2}{2m_{\mathcal{G}}^2}\,(\bar d_iP_Rb)^2.\ee
For the predicted $V_{d_R}$ this contribution has the opposite sign to that of $Z_2$ and lowers $\Delta M_{B_s}$ and $\Delta M_{B_d}$ by nearly the same fraction, because it contains the same CKM factors as the SM amplitude. Since both contributions scale as $1/\La^2$, their relative size is determined by $m_{\mathcal{G}}$ and by $k=\La_2/\La_1$. At the bounds $\La_1=4.1$, $3.0$ and $2.3$~TeV of Sect.~\ref{sec:fcnc}, a mass of $30$~GeV lowers $\Delta M_{B_d}$ by $4.9$, $3.6$ and $4.5\%$ and thus overcompensates the increase of $2.2\%$ due to $Z_2$. For heavy $H_2$ and $\mathcal{A}$, the bounds from $Z_2$ and $\mathcal{G}$ together become
\be \La_1\gtrsim4.3,\ 2.6,\ 2.3~\mathrm{TeV},\qquad2.5,\ 1.4,\ 1.3~\mathrm{TeV},\qquad2.0,\ 2.0,\ 1.2~\mathrm{TeV}\label{Gbounds}\ee
for $m_{\mathcal{G}}=20$, $30$ and $50$~GeV, respectively, where the three numbers refer to $k=0.5$, $1$ and $1.5$. For $\La_2\ll\La_1$ one has $f_{\mathcal{G}}\simeq\La_2$, the $Z_2$ contribution is negligible, and the lower ends of the allowed ranges imply
\be \La_2\gtrsim1.4~\mathrm{TeV}\times\frac{30~\mathrm{GeV}}{m_{\mathcal{G}}}.\label{La2G}\ee
Compared with the bounds from $Z_2$ alone, the exchange of $\mathcal{G}$ thus relaxes the lower limit on $\La_1$ for $k\gtrsim0.5$ and $m_{\mathcal{G}}\simeq30$--$50$~GeV, whereas for $\La_2\ll\La_1$ it is the origin of the lower limit on $\La_2$. A measurement of the mass of $\mathcal{G}$ would therefore constrain the breaking scales.

For $V_{d_R}=V_{\rm CKM}$ the couplings to $\bar b_Rq_L$ and $\bar b_Lq_R$ have equal size (Appendix~\ref{app:G}), and the left--right operator dominates. The exchange of $\mathcal{G}$ then raises the mass differences, and for $\La_2\ll\La_1$ the bound becomes
\be \La_2\gtrsim4.2~\mathrm{TeV}\times\frac{30~\mathrm{GeV}}{m_{\mathcal{G}}}\qquad(V_{d_R}=V_{\rm CKM}).\label{La2GCKM}\ee

In both cases, exchange of $\mathcal{G}$ changes $\varepsilon_K$ by about $10^{-3}$ or less and the rate of $B_s\to\mu^+\mu^-$ by less than $1\%$. Since the contributions of $Z_2$ and $\mathcal{G}$ carry the CKM factors of the SM amplitude, the phases of $B_{d,s}$ mixing are not affected for the predicted $V_{d_R}$, and the ratio $\Delta M_{B_d}/\Delta M_{B_s}$ changes by less than $3\%$ in the allowed region of Sect.~\ref{sec:DM}. The determinations of the CKM parameters from these two quantities are therefore hardly affected, whereas $\Delta M_{B_s}$ and $\Delta M_{B_d}$ themselves can be lower by up to about $9\%$. In the following, we consider masses of $20$--$50$~GeV and take $30$~GeV as a representative value.

For such masses, the SM-like Higgs boson can also decay into $\mathcal{G}\mathcal{G}$. With $\mathcal{L}\supset-\frac12g_{h\mathcal{G}\mathcal{G}}h\mathcal{G}\mathcal{G}$ the coupling is
\be g_{h\mathcal{G}\mathcal{G}}=(m_h^2-2m_{\mathcal{G}}^2)\sum_{i=1}^4\frac{a_i^2Z_{hi1}}{\mathcal{V}_i}+m_{\mathcal{G}}^2\left(\frac{5Z_{h31}}{\La_1}+\frac{4Z_{h41}}{\La_2}\right),\label{ghGG}\ee
where $Z_{hi1}$ is the component of $h$ along $S_i$ and $(\mathcal{V}_1,\mathcal{V}_2,\mathcal{V}_3,\mathcal{V}_4)=(v_1,v_2,\La_1,\La_2)$. The first term is the usual Goldstone coupling~\cite{Weinberg:2013kea}, and the second one comes from Eq.~(\ref{DeltaV}). The branching ratio grows with the Higgs--singlet admixture, as does the scattering of the right-handed neutrinos on nucleons, so that the LZ limit restricts both quantities. For $m_{\mathcal{G}}=30$~GeV, this leaves branching ratios that are typically of order $10^{-5}$ and reach about $7\times10^{-4}$ in the 2F and $1.1\times10^{-3}$ in the FS scenario; for $m_{\mathcal{G}}=50$~GeV the largest value is $1.5\times10^{-3}$. These values are well below the present limit of $0.12$ on undetected decays~\cite{ATLAS:2022vkf}. For the similar decay into two pseudoscalars that decay into $b\bar b$, future $e^+e^-$ Higgs factories are expected to reach $(3$--$9)\times10^{-4}$~\cite{Liu:2016zki}, so that only the upper end of the predicted range is within their reach; we are not aware of a study for $b\bar s$.

Since the DM particles are much heavier than $\mathcal{G}$, its mass has a negligible effect on the relic abundance in the parameter region of interest. Moreover, $\mathcal{G}$ does not contribute to the leading spin-independent scattering cross sections at tree level. Therefore, we set $m_{\mathcal{G}}=0$ in the relic-density and scattering calculations of Sect.~\ref{sec:DM}, but not in the flavor constraints.

\section{\label{sec:DM}Two-component dark matter}

The two stable particles of the model are the lightest $\mathbb{Z}_2$-odd state and $\nu_{3R}$. The former can be either the fermion $\nu_{1R}$ (2F scenario) or the inert scalar $I_2$ (FS scenario), and both possibilities reproduce the observed relic abundance by thermal freeze-out in the model without $\Phi$~\cite{Loi:2026uvx}. In that model the right-handed neutrinos scatter on nucleons only through the Higgs--singlet mixing generated by the portal couplings $\la_{7,8}$. These couplings were omitted in Ref.~\cite{Loi:2026uvx}, which explains the tiny values $\sigma^{\rm SI}\sim10^{-60}$--$10^{-56}$~cm$^2$ obtained there. In the presence of $\Phi$, the coupling $\la$ produces such a mixing even if $\la_{7,8}$ are negligible, and the scalars $H_2$, $\mathcal{A}$ and $\mathcal{H}_1^\pm$ appear both as mediators and as final states in DM annihilation.

\subsection{Coupled Boltzmann equations}

We label the $\mathbb{Z}_2$-odd sector by 1 and $\nu_{3R}$ by 2. The odd particles $\mathcal{X}_a$, i.e. $\nu_{1,2R}$, $R_{1,2}$, $I_{1,2}$ and $\mathcal{H}_2^{\pm}$, are kept in chemical equilibrium with each other by decays and by scattering off the thermal bath, and the heavier ones eventually decay into the lightest one. Therefore, it is sufficient to follow their total number density $n_1=\sum_an_{\mathcal{X}_a}$, with $n_{\mathcal{X}_a}/n_1=\bar n_{\mathcal{X}_a}/\bar n_1$~\cite{Griest:1990kh}, where a bar denotes equilibrium densities. The evolution of $n_1$ and of the $\nu_{3R}$ density $n_2$ is governed by the coupled Boltzmann equations~\cite{Belanger:2014vza}
\bea
\fr{dn_1}{dt}+3Hn_1&=&-\langle\sigma v\rangle_{11\to00}\left(n_1^2-\bar n_1^2\right)-\langle\sigma v\rangle_{11\to22}\left(n_1^2-\fr{\bar n_1^2}{\bar n_2^2}\,n_2^2\right),\label{BE1}\\
\fr{dn_2}{dt}+3Hn_2&=&-\langle\sigma v\rangle_{22\to00}\left(n_2^2-\bar n_2^2\right)+\langle\sigma v\rangle_{11\to22}\left(n_1^2-\fr{\bar n_1^2}{\bar n_2^2}\,n_2^2\right),\label{BE2}
\eea
where $H$ is the Hubble rate and 0 stands for the $\mathbb{Z}_2$-even particles other than $\nu_{3R}$. The thermally averaged cross sections of the odd sector are
\be \langle\sigma v\rangle_{11\to ij}=\sum_{a,b}\fr{\bar n_{\mathcal{X}_a}\bar n_{\mathcal{X}_b}}{\bar n_1^2}\,\langle\sigma v\rangle_{\mathcal{X}_a\mathcal{X}_b\to ij},\label{sigeff}\ee
where the terms with $a=b$ describe the annihilation of each odd particle and those with $a\neq b$ coannihilation.

The last terms of Eqs.~(\ref{BE1}) and~(\ref{BE2}) describe the conversion between the two components and cancel in the sum of the two equations. They include the inverse process, since detailed balance implies $\bar n_1^2\langle\sigma v\rangle_{11\to22}=\bar n_2^2\langle\sigma v\rangle_{22\to11}$. Semi-annihilation and coannihilation of $\nu_{3R}$ with the $\mathbb{Z}_2$-odd states are forbidden by the parity $\nu_{3R}\to-\nu_{3R}$ of the renormalizable Lagrangian.

\subsection{Scan and constraints}

We solve Eqs.~(\ref{BE1}) and~(\ref{BE2}) with \texttt{micrOMEGAs}~7.1.10~\cite{Alguero:2023zol}, taking into account all annihilation, coannihilation and conversion channels and the exact scalar mixing. As the would-be Goldstone bosons are not included, the cross sections are computed in unitary gauge. For DM masses close to the narrow resonances we have repeated the thermal averages of the allowed points with an independent integration over the resonance peaks. The total abundance changes by a few percent for most of them and by less than $10\%$ for all. This can exceed the width of the window in Eq.~(\ref{omegawindow}), but it can be compensated by a small change of the DM masses. For the nucleon matrix elements we use $\sigma_{\pi N}=34$~MeV and $\sigma_s=42$~MeV, the default values of \texttt{micrOMEGAs}. The Majorana Yukawa couplings of the right-handed neutrinos are taken to be flavor diagonal, so that $N_{\al R}=\nu_{\al R}$, $M_\al=m_{\nu_{\al R}}$ and $M_3=m_{\nu_{3R}}$. Perturbativity, $|f^\nu|\leq\sqrt{4\pi}$, then requires $m_{\nu_{1,2R}}\leq\sqrt{2\pi}\La_1$ and $m_{\nu_{3R}}\leq\sqrt{2\pi}\La_2$.

The parameter ranges are summarized in Table~\ref{tab:scan}. The coupling $\la_5$ is set to zero because it enters the CP-even mass matrix only in the combination $\la_5+\la_6$, and its effect on $m_h$ is absorbed by $\la_1$. The coupling $\la_2$ is fixed at $0.2$; with $\la_2=0.05$ or $1$ the relic abundances of the allowed points change by less than $3\%$ and, for the predicted $V_{d_R}$, the ends of the allowed ranges by at most about $20\%$. The Higgs--singlet admixture of individual points changes by up to a factor of $8$, but its largest value remains the same. Perturbativity is imposed as an upper limit of $\sqrt{4\pi}$ on $10zg_X$, since $\chi_2$ has the largest charge, on the Yukawa couplings $f^\nu$ and on the couplings of the inert scalars. For the largest value, $g_X=0.35$, the one-loop Landau pole of $g_X$ lies about two orders of magnitude above the scale at which $g_X$ is defined, whereas for $\la_{12,13}$ at the upper limit a Landau pole appears less than one order of magnitude above this scale. If $\la_{12,13}$ are restricted to values below one, the allowed ranges given below remain almost the same. The self-couplings $\la_{3,4}$ have to compensate the loop corrections of Eq.~(\ref{betala4}), which are of order $(f^\nu_{33})^4/(16\pi^2)$, i.e. $0.1$ for $f^\nu_{33}=2$ and $1$ at the upper limit $\sqrt{4\pi}$, and are therefore varied up to $2$. The portal couplings $\la_{7,8,9,10}$ receive corrections of order $0.1$ from loops of the inert scalars and are varied up to $0.3$. In addition, we require the largest eigenvalue of the tree-level scalar scattering amplitudes at high energy to satisfy $|a_0|\leq1/2$.

\begin{table}[!htb]
\centering
\begin{tabular}{l|l}
\hline\hline
Parameter & Range \\
\hline
$k=\La_2/\La_1$ & $[0.1,1.5]$ for the predicted $V_{d_R}$, $[0.05,1.5]$ for $V_{d_R}=V_{\rm CKM}$\\
$\La_2$ & $[0.5,20]$~TeV, with $\La_1=\La_2/k\leq100$~TeV\\
$v_2$ & $[1,245]$~GeV\\
$g_X$ & $[0.01,\sqrt{4\pi}/10]$, with $m_{Z_2}\geq4$~TeV and $\delta=4g_Xv_2^2z/(g_Yv^2)\leq0.1$\\
$\la$ & $-|\la|$, $|\la|\in[10^{-4},1]$\\
$\la_3$, $\la_4$, $\la_{11}$ & $\la_{3,4}\in[0.01,2]$ , $\la_{11}\in[-2\sqrt{\la_3\la_4},2\sqrt{\la_3\la_4}]$\\
$\la_{7,8,9,10}$ &  $|\la_i|\in[10^{-3},0.3]$\\
$\la_1$ & from $m_h=125$~GeV, $0<\la_1\leq1$\\
$\la_2$, $\la_5$, $\la_6$ & $0.2$, $0$, $0.1$\\
$\la_{12}$, $\la_{13}$ & $[0.1,\sqrt{4\pi}]$\\
$\la_{23}$, $\la_{24}$ & $[-\sqrt{4\pi},\sqrt{4\pi}]$\\
$\la_{14},\dots,\la_{22}$ & from the lower bounds in Eqs.~(\ref{bfb1})--(\ref{bfb5}) to $\sqrt{4\pi}$, with $\mu^2_{5,6}>0$\\
$h^\nu_{a\beta}$, $\la'$ & $h^\nu\in[10^{-3},0.1]$, $|\la'|\leq\min(0.1,\,10^{-4}/\max_a(\sum_\beta|h^\nu_{a\beta}|^2)^{1/2})$\\
2F masses & $m_{\nu_{1R}}\in[0.5\,{\rm TeV},\min(40\,{\rm TeV},\sqrt{2\pi}\La_1)]$, $m_{\nu_{2R}}\in[m_{\nu_{1R}},\sqrt{2\pi}\La_1]$, $1.001\,m_{\nu_{1R}}<m_{I_2}\leq10\,m_{\nu_{1R}}$\\
FS masses & $m_{I_2}\in[0.5\,{\rm TeV},\min(40\,{\rm TeV},\sqrt{2\pi}\La_1)]$, $m_{\nu_{1R},\nu_{2R}}\in[m_{I_2},\sqrt{2\pi}\La_1]$\\
$m_{\nu_{3R}}$ & $[0.5\,{\rm TeV},\sqrt{2\pi}\La_2]$\\
inert sector & $M_\phi=m_{I_2}+\Delta$, $\Delta\in[0.1,20]$~TeV, $\kappa_1\in[0.1,3]\,M_\phi$, $\kappa_2\in[0.1,3]\,\La_2$;\\
 & $m_{R_{1,2}}$, $m_{I_1}$ and $\theta_{R,I}$ from the mass matrices, $m^2_{\mathcal{H}_2^\pm}=M_\phi^2+(\la_{23}v_1^2+\la_{24}v_2^2)/2$\\
\hline\hline
\end{tabular}
\caption{\label{tab:scan}Parameter ranges. In addition we impose the tree-level and one-loop vacuum conditions of Sect.~\ref{sec:model}, perturbative unitarity, $Z_{h31}^2+Z_{h41}^2\leq0.1$, $m_{H_3}\geq130$~GeV and $-0.089\leq T\leq0.131$ for the inert doublet.}
\end{table}

We investigate both scenarios for a continuous range of $k\equiv\La_2/\La_1=t_{\theta_2}$, for the predicted $V_{d_R}$ and for comparison with $V_{d_R}=V_{\rm CKM}$. The small entries of Eq.~(\ref{VdRpred}) matter only for the flavor constraints and are neglected in the relic abundance and in the scattering on nucleons. The mass $m_{\nu_{3R}}$, and in the 2F scenario also $m_{\nu_{1R}}$, is adjusted such that the total abundance lies in the $3\sigma$ range of Planck~\cite{Planck:2018vyg},
\be 0.1164\leq(\Omega_1+\Omega_2)h^2\leq0.1236.\label{omegawindow}\ee
This window contains only the experimental error; the theoretical uncertainty of the tree-level annihilation cross sections is not included.

The neutrino Yukawa couplings $h^\nu$ are varied independently of the light-neutrino masses, since they play a negligible role in the DM phenomenology: the $t$-channel contributions from inert scalar exchange to $\nu_{1R}\nu_{1R}\to\nu_L\nu_L,\,\ell^+\ell^-$ are of order $(h^\nu)^4$ and are further suppressed by helicity or velocity. For the inert spectra considered here, Eq.~(\ref{numdd}) and the oscillation data typically correspond to $|\tilde h|\simeq0.002$--$0.01$ in the 2F and $4\times10^{-4}$--$0.007$ in the FS scenario. The branching ratio of $\mu\to e\gamma$ is then at most of order $10^{-15}$, far below the limit of $1.5\times10^{-13}$~\cite{MEGII:2025gzr}, which is not imposed on the larger values of $h^\nu$ in the scan, since these have no effect on the results.

For the inert scalars we take $m_{I_2}$, $M_\phi$, $\kappa_1$, $\kappa_2$ and $\la'$ as input, with $I_2$ mostly singlet, so that doublet-like scalar DM is not covered. The remaining masses and the mixing angles $\theta_{R,I}$ then follow from the exact diagonalization of the inert mass matrices.

We consider the following three sets of constraints, which are applied successively:
\begin{enumerate}
\item[(i)] ATLAS: the dilepton bound on $m_{Z_2}$ as a function of $g_X$, for decays into SM particles only (Sect.~\ref{sec:collider}).
\item[(ii)] Flavor: all observables of Table~\ref{tab:flavor}, including $Z_2$, $H_2$, $\mathcal{A}$ and $\mathcal{H}_1^\pm$ as well as $\mathcal{G}$ with $m_{\mathcal{G}}=30$~GeV. The results for $20$ and $50$~GeV are given in Sect.~\ref{sec:DMsum}.
\item[(iii)] Direct detection: $\sum_i\xi_i\sigma_i^{\rm SI}/\sigma_{\rm LZ}(m_i)\leq1$, with $\xi_i=\Omega_i/\Omega_{\rm DM}$ and the LZ 2024 limit~\cite{LZ:2024zvo}. The limits of XENONnT~\cite{XENON:2025vwd} and PandaX-4T~\cite{PandaX:2024qfu} are shown for comparison. Since both components scatter on the same target, we define the effective cross section
\be \sigma_{\rm eff}(m_i)\equiv\left(r_1+r_2\right)\sigma_{\rm LZ}(m_i),\hs r_i=\frac{\xi_i\sigma_i^{\rm SI}}{\sigma_{\rm LZ}(m_i)}, \label{seff}\ee
i.e. the cross section of a single DM candidate of mass $m_i$ that gives the same LZ signal as the two components together. The exclusion condition then reads $\sigma_{\rm eff}(m_i)>\sigma_{\rm LZ}(m_i)$ for both $i=1$ and $2$.
\end{enumerate}
The density of points in the following figures reflects the priors of the scan and has no statistical meaning. We therefore quote ranges of allowed points.

\begin{figure}[!htbp]\centering\includegraphics{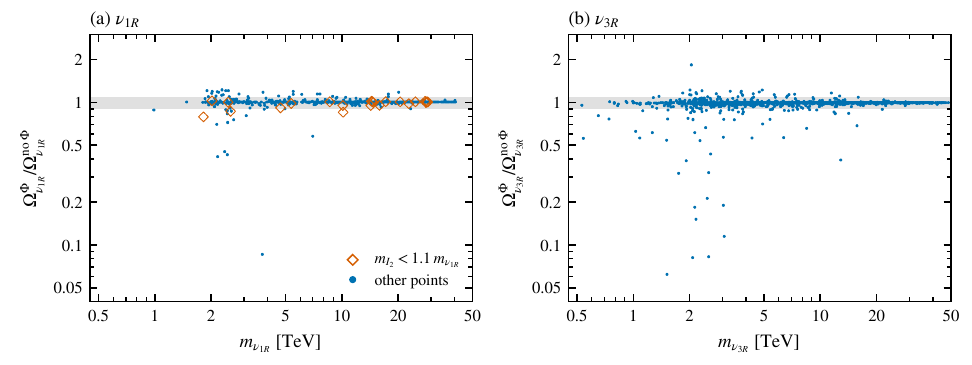}
	\caption{\label{figPhiratio}Ratio of the relic abundance with $\Phi$ to that without $\Phi$ for the same parameters of the 2F scenario, taken separately for each component and shown versus its mass: (a) $\nu_{1R}$ and (b) $\nu_{3R}$. All points satisfy the scalar, ATLAS and flavor constraints and have $\la_{11}\geq0$. For DM masses between $0.6$ and $1.02$ times $m_{Z_2}/2$ the abundances are obtained with the integration over the resonance peak described in the text, except for $\nu_{1R}$ with a coannihilation partner within $20\%$. Only components with $\Omega_ih^2<3$ in at least one of the two models are shown.
		Gray band: $\pm10\%$. Open orange diamonds in (a): $m_{I_2}<1.1\,m_{\nu_{1R}}$, where $\nu_{1R}$ coannihilates with $I_2$.}
\end{figure}

The effect of $\Phi$ on the relic abundance is shown in Fig.~\ref{figPhiratio}, which compares the abundance of each component with and without $\Phi$ for the same parameters of the 2F scenario, using the parameter identification of Ref.~\cite{Loi:2026uvx}. The two results agree within $10\%$ in most of the parameter space, and typically within $20\%$ close to the $Z_2$ resonance, whose width increases due to the additional decay channels. The exceptions are mostly reductions, by up to a factor of about $16$, and in a few cases increases by up to a factor of $1.8$. They appear where $2m_{\rm DM}$ is close to the mass of $H_2$, $H_3$, $H_4$ or $Z_2$. Apart from these cases, $\Phi$ affects DM mainly through direct detection and the flavor constraints.

\subsection{Two-fermion dark matter: masses}

\begin{figure}[!htbp]\centering\includegraphics{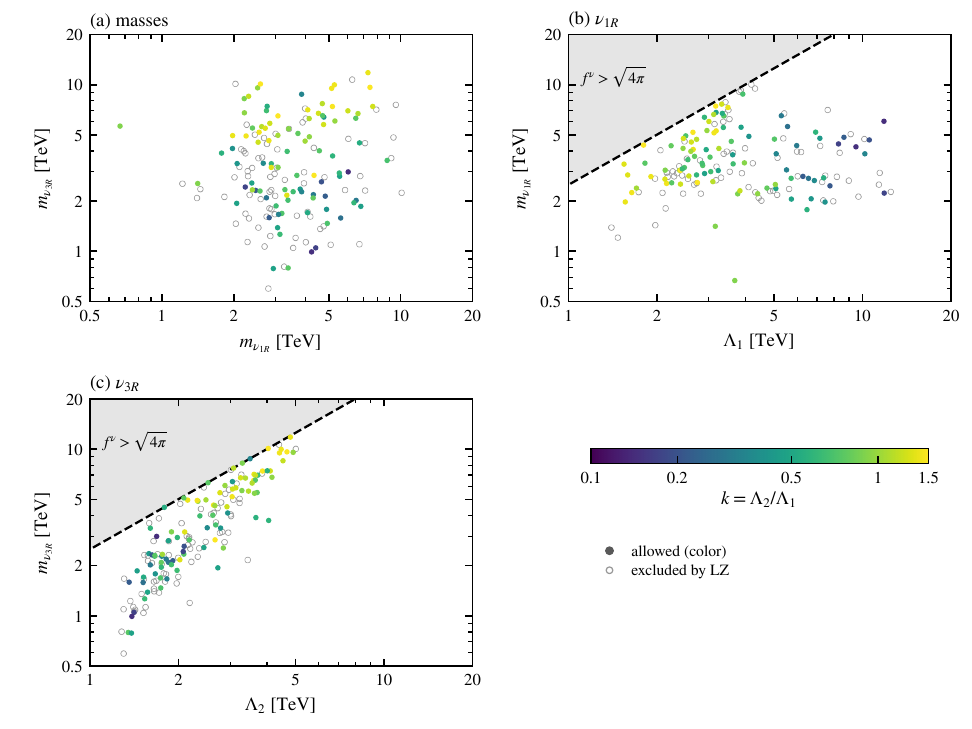}
	\caption{\label{figDM1}2F scenario with $0.1164\leq\Omega h^2\leq0.1236$, the ATLAS limit and all flavor constraints satisfied: (a) masses of the two components, (b) $m_{\nu_{1R}}$ versus $\La_1$ and (c) $m_{\nu_{3R}}$ versus $\La_2$. Filled points are allowed, colored by $k=\La_2/\La_1$; open points are excluded by LZ. In the gray regions the Yukawa coupling that generates the mass exceeds $\sqrt{4\pi}$.}\end{figure}

The masses of $\nu_{1R}$ and $\nu_{3R}$ compatible with the relic abundance, the ATLAS limit and the flavor constraints are shown in Fig.~\ref{figDM1}. The abundance of each component is linked to the breaking scale that generates its mass. As shown in panel (c), the abundance of $\nu_{3R}$ requires a mass that grows approximately as $\La_2^2$, because the annihilation cross section scales as $m_{\nu_{3R}}^2/\La_2^4$. The mass approaches the perturbativity limit $f^\nu_{33}=\sqrt{4\pi}$ at $\La_2\simeq5$~TeV. Similarly, the abundance of $\nu_{1R}$ limits $\La_1$ (panel (b)). Typically, $\nu_{1R}$ annihilates close to the $Z_2$ resonance, $2m_{\nu_{1R}}\simeq m_{Z_2}$, or coannihilates with $\nu_{2R}$ or $I_2$. Away from the resonance and without coannihilation the abundance requires $\La_1\lesssim9$~TeV, and close to the resonance $\La_1\lesssim12$~TeV. Coannihilation with an $I_2$ that is degenerate with $\nu_{1R}$ within about $1\%$ allows values of up to about $30$~TeV, but the points with the largest $\La_1$ are excluded by the flavor constraints, because their doublet-like scalars are too light. The ranges allowed by all constraints are listed in Table~\ref{tab:DMsummary}. The largest $\La_1$ occur only close to the $Z_2$ resonance; without resonance and coannihilation the allowed points have $\La_1\simeq2.5$--$7$~TeV. The values of $m_{\nu_{1R}}$ below about $1.8$~TeV require $2m_{\nu_{1R}}\simeq m_{H_3}$ or $m_{H_4}$. The allowed points reach the largest ratio $k=1.5$ of the scan, so that somewhat larger $\La_2$ and $m_{\nu_{3R}}$ are possible for $k>1.5$. Neither component is negligible: $\nu_{3R}$ provides between $6\%$ and $89\%$ of the DM.

\subsection{Two-fermion dark matter: direct detection}

The right-handed neutrinos scatter on nuclei through the exchange of the CP-even scalars, since $Z_2$ exchange between their axial-vector and the vector-like quark couplings gives no spin-independent contribution. As they couple only to the singlets, the cross section is controlled by the Higgs--singlet admixture $Z_{h31}^2+Z_{h41}^2$, which receives contributions from $\la$ and from the portal couplings $\la_{7,8,9,10}$. The elements of $M_S^2$ that mix the SM-like combination $c_{\theta_1}S_1+s_{\theta_1}S_2$ with the two singlets are $[(\la_7v_1^2+\la_9v_2^2)\La_1-|\la|v_1v_2\La_2]/v$ for $S_3$ and $[(\la_8v_1^2+\la_{10}v_2^2)\La_2-|\la|v_1v_2\La_1]/v$ for $S_4$. The two sources are therefore comparable if $|\la|v_2/v_1$ is of the order of $\la_{7,8}$ times a ratio of the VEVs, and they can also cancel. For scan points with $|\la_{7,8}|<3\times10^{-3}$, the cross section of $\nu_{3R}$ calculated without the contribution of $\la$ to the mixing is at most $5\times10^{-47}$~cm$^2$ in both scenarios, whereas it reaches $4\times10^{-44}$~cm$^2$ if this contribution is included. For the full range of $\la_{7,8,9,10}$, however, the contribution of the portal couplings is usually the larger one, so that a correlation between flavor observables and direct detection is expected only if the portal couplings are small.

\begin{figure}[!htbp]\centering\includegraphics{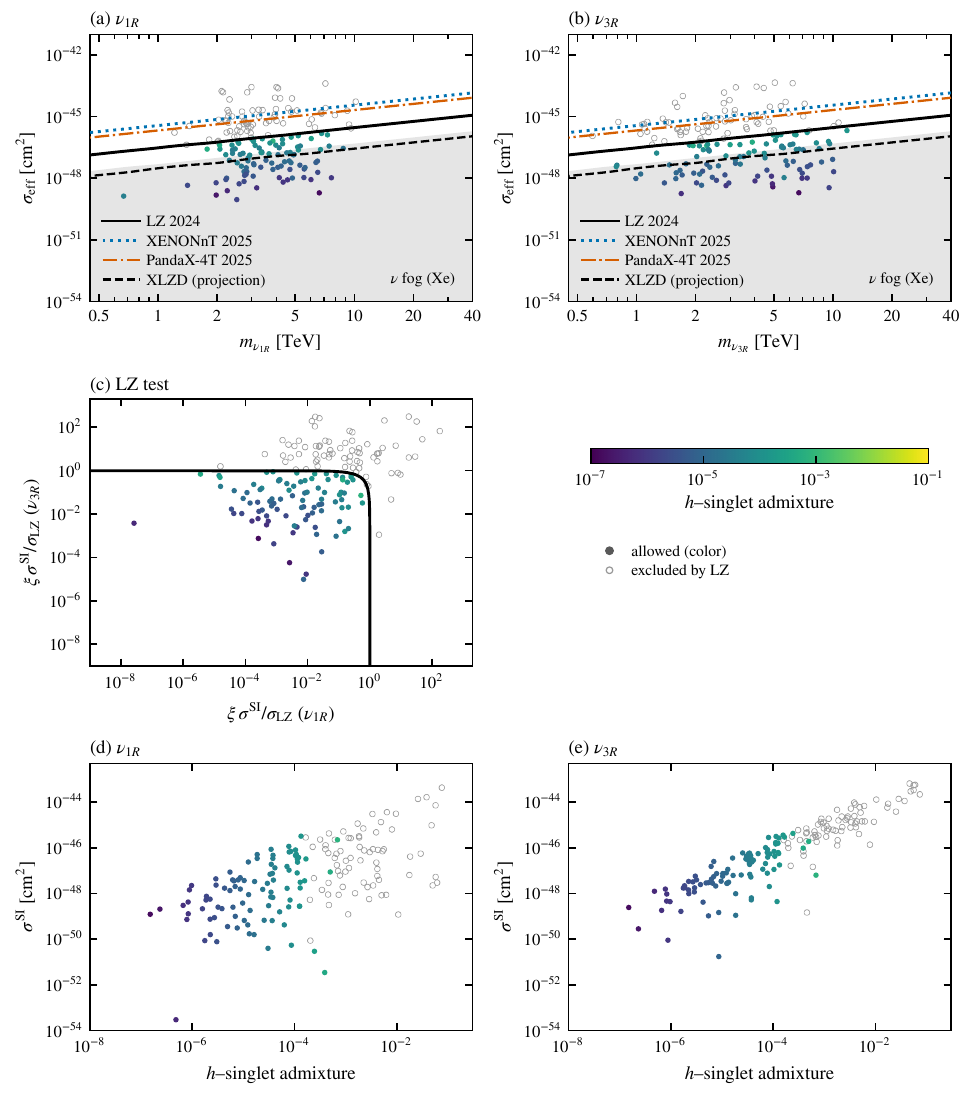}
	\caption{\label{figDM2}Direct detection in the 2F scenario, with the relic density, ATLAS and flavor constraints satisfied. (a), (b): effective cross section, Eq.~(\ref{seff}), at the mass of $\nu_{1R}$ and of $\nu_{3R}$, with the experimental limits, the XLZD projection and the xenon neutrino fog (gray); above $10$~TeV these curves are extrapolated as $\sigma\propto m$. (c): $r_i$ for the two components; the region above the line $r_1+r_2=1$ is excluded. (d), (e): cross section per nucleon versus the Higgs--singlet admixture, which also determines the color.}\end{figure}

Figures~\ref{figDM2}(a) and~\ref{figDM2}(b) show the effective cross section defined in Eq.~(\ref{seff}) as a function of the mass of each component, together with the current experimental limits, the projected sensitivity of XLZD~\cite{XLZD:2024nsu}, and the xenon neutrino fog~\cite{OHare:2021utq}. The cross section per nucleon, shown in Figs.~\ref{figDM2}(d) and~\ref{figDM2}(e), reaches $6\times10^{-44}$~cm$^2$, well within the reach of present experiments. The two ratios $r_i$ are displayed separately in Fig.~\ref{figDM2}(c). In most of the excluded region one component alone already exceeds the limit.

At multi-TeV masses all limits scale as $\sigma\propto m$ within a few percent, so that $\sigma_{\rm eff}$ can also be compared with the other curves. The LZ limit is stronger than those of XENONnT and PandaX-4T by factors of about $12$ and $7$, and these do not exclude additional parameter space in either scenario. XLZD will probe a large part of the remaining region, down to the neutrino fog.

The dependence of the cross section per nucleon on the Higgs--singlet admixture is shown in Figs.~\ref{figDM2}(d) and~\ref{figDM2}(e). Both components follow the same trend, with a spread arising from interference among the contributions from $h$, $H_3$ and $H_4$ exchange. LZ excludes all points of the 2F scenario with an admixture above $7\times10^{-4}$. This is far below the sensitivity of the Higgs coupling measurements discussed in Sect.~\ref{sec:collider}, so that direct detection provides by far the most sensitive probe of the Higgs--singlet mixing.

\subsection{Fermion--scalar dark matter}

\begin{figure}[!htbp]\centering\includegraphics{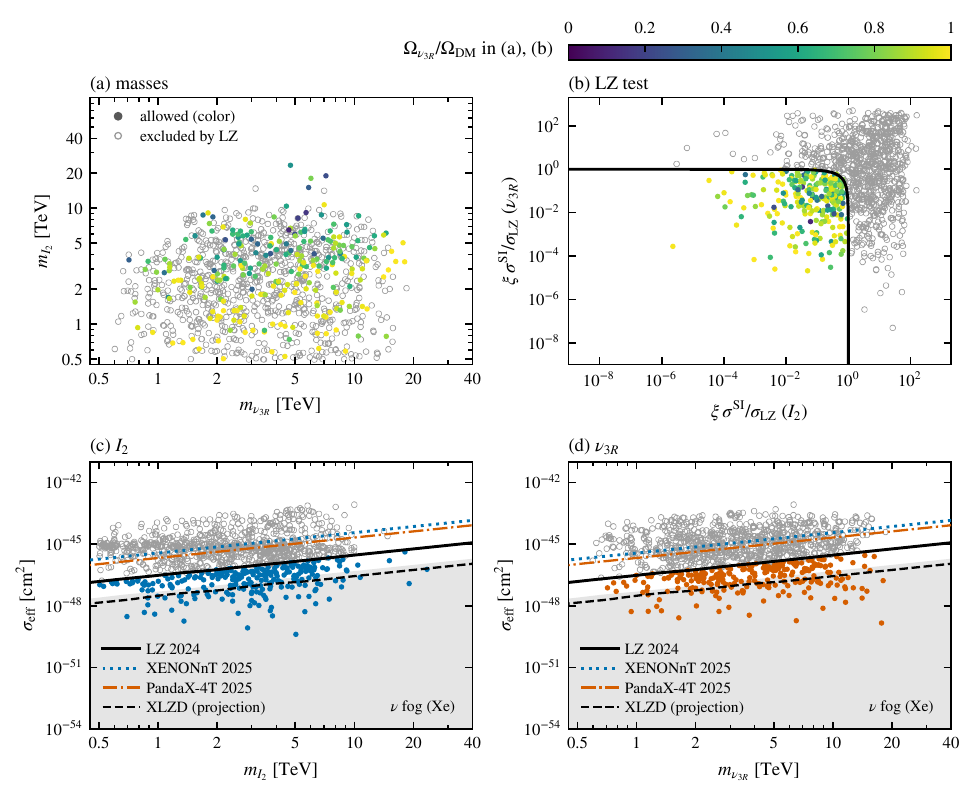}
	\caption{\label{figDM3}FS scenario ($I_2$ and $\nu_{3R}$), with the relic density, ATLAS and flavor constraints satisfied. (a): masses, colored by $\Omega_{\nu_{3R}}/\Omega_{\rm DM}$. (b): $r_i$ for the two components as in Fig.~\ref{figDM2}(c), same color. (c), (d): effective cross section, Eq.~(\ref{seff}), at the masses of $I_2$ and $\nu_{3R}$, with the limits and projection of Fig.~\ref{figDM2}. Filled points are allowed, open points are excluded by LZ.}\end{figure}

The results for the FS scenario are shown in Fig.~\ref{figDM3}, and the allowed ranges are listed in Table~\ref{tab:DMsummary}. The abundance of $\nu_{3R}$ requires $\La_2\lesssim7.5$~TeV, except close to the resonance $2m_{\nu_{3R}}\simeq m_{Z_2}$, where larger values are possible. In contrast to the 2F scenario, $\nu_{3R}$ can provide almost the entire DM, and its share is never below $10\%$. The values of $m_{\nu_{3R}}$ and $\La_2$ exceed those of the 2F scenario, partly because $\nu_{3R}$ can annihilate into further channels. The scalar $I_2$ annihilates efficiently through the portals $\la_{15,17}$ to $H$ and $\Phi$ and $\la_{19,21}$ to the singlets, into $Z_2Z_2$ when this is kinematically allowed, and into pairs of $H_2$, $\mathcal{A}$ and $\mathcal{H}_1^\pm$ above their thresholds, and therefore usually has the smaller abundance. As these portals and the mass of $I_2$ are not tied to $\La_1$, the abundance does not limit $\La_1$, and we find allowed points up to $\La_1\simeq50$~TeV.

The direct detection signal is also different, because $I_2$ interacts with nucleons at tree level through the Higgs-portal couplings, particularly $\la_{15}$, without requiring Higgs--singlet mixing. The cross section per nucleon reaches $4\times10^{-43}$~cm$^2$ for large $\la_{15}$, which the relic abundance does not forbid. The LZ constraint, shown in panel (b), is therefore more severe than in the 2F scenario, although $I_2$ usually makes up the smaller part of the DM. It favors small values of $\la_{15}$. Panels (c) and (d) show the effective cross section defined in Eq.~(\ref{seff}) as a function of the masses of $I_2$ and $\nu_{3R}$, respectively. Either component can have the larger $r_i$ and would then be observed first, and a large part of the allowed region is within the reach of XLZD. A Higgs--singlet admixture above $10^{-3}$, up to $4\times10^{-3}$, survives only if the contributions of the exchanged scalars cancel.

\subsection{\label{sec:DMcomb}The breaking scales and the role of $V_{d_R}$}

\begin{figure}[!htbp]\centering\includegraphics{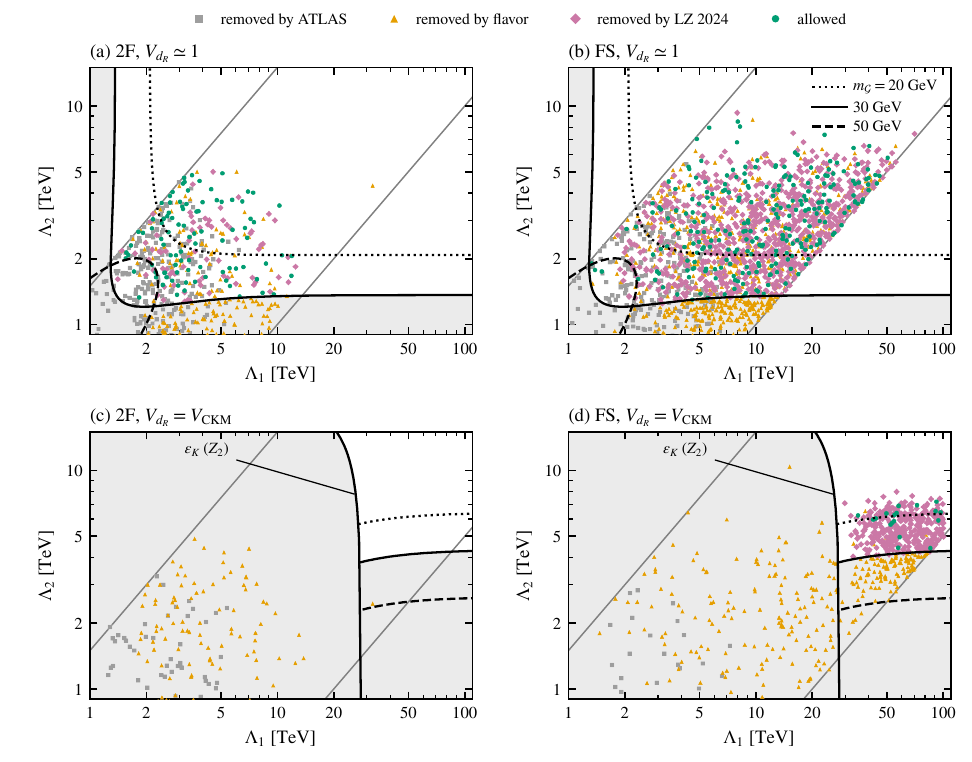}
	\caption{\label{figDM4}Constraints in the plane of the two breaking scales for the 2F (left) and the FS scenario (right). (a), (b): predicted $V_{d_R}\simeq1$; (c), (d): comparison case $V_{d_R}=V_{\rm CKM}$. All points have the correct relic density and are marked by the first constraint that excludes them, in the order ATLAS, flavor with $m_{\mathcal{G}}=30$~GeV, and LZ 2024; the allowed points are drawn on top. Black lines, except for the $\varepsilon_K$ boundary: lower limits from the flavor constraints with $Z_2$ and $\mathcal{G}$ exchange for heavy $H_2$ and $\mathcal{A}$ and three values of $m_{\mathcal{G}}$, in (c), (d) from $\Delta M_{B_d}$ and drawn for $\La_1>28$~TeV; the region excluded for $30$~GeV is shaded. In (c), (d) the shaded region at $\La_1\lesssim28$~TeV is excluded by $\varepsilon_K$ with $Z_2$ exchange alone. The isolated point in (c) is excluded for any $m_{\mathcal{G}}$ because of its light $H_2$. The points with $\La_1>28$~TeV in (d) are mostly from a separate scan in which the flavor constraints without $\mathcal{G}$ are imposed from the beginning. Points with $\La_2<0.9$~TeV or $\La_1<1$~TeV, which are all excluded, are not shown. Thin gray lines: smallest and largest ratio $\La_2/\La_1$ of the scan.}\end{figure}

Figure~\ref{figDM4} shows the constraints in the plane of the two breaking scales. For the predicted $V_{d_R}$ (panels (a) and (b)), the flavor constraints limit the scales from below. As discussed in Sect.~\ref{sec:Gpheno}, this limit moves with the mass of $\mathcal{G}$, as indicated by the three lines: for $\La_2\ll\La_1$ it is due to the exchange of $\mathcal{G}$ and restricts only $\La_2$, Eq.~(\ref{La2G}), whereas for comparable scales and $m_{\mathcal{G}}=30$ or $50$~GeV the contributions of $Z_2$ and $\mathcal{G}$ partly cancel. The points removed by flavor above the line for $30$~GeV have light doublet-like scalars and are excluded mainly by $B_s\to\mu^+\mu^-$, which requires $m_{H_2}\gtrsim270$~GeV. The abundance of $\nu_{3R}$ limits $\La_2$ from above. In the 2F scenario, the abundance of $\nu_{1R}$ in addition limits $\La_1$, so that the allowed region is bounded on all sides. In the FS scenario it extends to large $\La_1$, up to the smallest ratio $k=0.1$ considered.

For $V_{d_R}=V_{\rm CKM}$ (panels (c) and (d)), the $Z_2$ contribution to $\varepsilon_K$ alone requires $(16\La_1^2+25\La_2^2)^{1/2}\geq112$~TeV (Sect.~\ref{sec:fcnc}), i.e. $\La_1\gtrsim28$~TeV for $\La_2\ll\La_1$, and the exchange of $H_2$ and $\mathcal{A}$ strengthens this bound unless $|\la|$ is large. In the 2F scenario, the abundance of $\nu_{1R}$ keeps the combination of the scales below about $45$~TeV, or $55$~TeV close to the $Z_2$ resonance, so that both requirements are incompatible. The only exception is coannihilation with an $I_2$ that is degenerate with $\nu_{1R}$ at the percent level, as for the isolated point in panel (c). In a dedicated search with $m_{\nu_{1R}}$ up to $250$~TeV we have found no 2F point that satisfies both the relic density and the flavor constraints, although such degenerate spectra are sampled only sparsely. In the FS scenario the abundance does not limit $\La_1$. For $k\gtrsim0.3$ the abundance of $\nu_{3R}$ (away from the $Z_2$ resonance) and $\varepsilon_K$ exclude each other, but for smaller ratios both can be satisfied. A small part of these points also passes LZ, at $\La_1\simeq35$--$96$~TeV and $k\lesssim0.18$ (Table~\ref{tab:DMsummary}). The largest $\La_1$ is close to the limit of the scan, and the lower end of $\La_2$ is due to the exchange of $\mathcal{G}$, Eq.~(\ref{La2GCKM}).

Consequently, thermal two-component DM does not by itself require the predicted form of $V_{d_R}$. However, for $V_{d_R}=V_{\rm CKM}$ a hierarchy $\La_2\ll\La_1$ and a sizable $|\la|$ are necessary, and $m_{Z_2}\gtrsim22~\mathrm{TeV}\times(g_X/0.1)$ is beyond the reach of the LHC except for very small $g_X$. Breaking scales of a few TeV are allowed if the right-handed down quarks are nearly aligned with their mass eigenstates. While this alignment has to be assumed in the original model, it emerges naturally from the gauge-charge assignments in the renormalizable model, where quark mixing is generated through $\Phi$.

\subsection{\label{sec:DMsum}Summary of the viable parameter space}

Finally, the parameter ranges compatible with all constraints are summarized in Table~\ref{tab:DMsummary}. The ends of the ranges depend on the assumptions as follows. For $m_{\mathcal{G}}=20$~GeV, the lower limit on $\La_2$ increases to $2.1$~TeV, and the smallest $m_{\nu_{3R}}$ becomes $1.9$ (2F) and $1.7$~TeV (FS), while for $50$~GeV $\La_2$ can be as low as $0.8$~TeV. If $\mathcal{G}$ is so heavy that its exchange can be neglected, the smallest $\La_1$ of the allowed points increases to $2.4$ (2F) and $2.8$~TeV (FS), because the compensation of the $Z_2$ contribution to $\Delta M_{B_{s,d}}$ is absent, whereas $\La_2$ can be as low as $1.2$ and $0.7$~TeV. The upper ends do not change. For $V_{d_R}=V_{\rm CKM}$ and $m_{\mathcal{G}}=20$~GeV only $\La_2\simeq6.3$--$7.2$~TeV remains. If the one-loop potential is required to be stable up to $10\La_i$ instead of $3\La_i$, the upper ends of the mass and scale ranges decrease by less than $25\%$, and allowed points remain in all three columns of the table. The allowed values of $g_X$ extend from $0.05$ to $0.34$ in the 2F and from $0.01$ to $0.35$ in the FS scenario, i.e. up to the perturbativity limit, and from $0.01$ to $0.09$ for $V_{d_R}=V_{\rm CKM}$. Some of the ends are set by isolated points: apart from one point at $0.7$~TeV, $m_{\nu_{1R}}$ is larger than $1.4$~TeV. The upper ends of the DM masses are partly determined by the perturbativity limit on $f^\nu$.

DM annihilates today mainly through $\nu_{3R}\nu_{3R}\to H_{3,4}\mathcal{G}$, which is not suppressed at low velocity, through the same channels for $\nu_{1R}\nu_{1R}$ in part of the 2F points, and through $I_2I_2$ annihilation in part of the FS points. The rate weighted with the abundance fractions is typically $1$--$2\times10^{-26}$~cm$^3$/s and at most $3\times10^{-26}$~cm$^3$/s in the 2F and $9\times10^{-26}$~cm$^3$/s in the FS scenario. This is of the same order as the H.E.S.S. limits for the inner Galaxy, which reach $3.7\times10^{-26}$~cm$^3$/s for $W^+W^-$ at $1.5$~TeV and a cuspy density profile but are weaker by about two orders of magnitude for a cored one~\cite{HESS:2022ygk}. Since the final states contain many jets, for which we are not aware of a dedicated limit, we do not impose a constraint from indirect detection.

\begin{table}[!htb]
\centering
\begin{tabular}{lccc}
\hline\hline
 & 2F ($\nu_{1R}$, $\nu_{3R}$) & FS ($I_2$, $\nu_{3R}$) & FS, $V_{d_R}=V_{\rm CKM}$\\
\hline
$\La_1$ [TeV] & $1.5$--$12$ & $1.3$--$50$ & $\geq35$\\
$\La_2$ [TeV] & $1.4$--$4.9$ & $1.3$--$8.5$ & $4.4$--$7.2$\\
$\La_2/\La_1$ & $0.14$--$1.5$ & $0.1$--$1.5$ & $\leq0.18$\\
$m_{\nu_{1R}}$ or $m_{I_2}$ [TeV] & $0.7$--$8.8$ & $0.5$--$24$ & $1.1$--$24$\\
$m_{\nu_{3R}}$ [TeV] & $0.8$--$12$ & $0.7$--$18$ & $3.3$--$18$\\
$\Omega_{\nu_{3R}}/\Omega_{\rm DM}$ & $0.06$--$0.89$ & $\geq0.11$ & $\geq0.67$\\
Higgs--singlet admixture & $\leq7\times10^{-4}$ & $\leq4\times10^{-3}$ & $\leq4\times10^{-4}$\\
\hline\hline
\end{tabular}
\caption{\label{tab:DMsummary}Parameter ranges allowed by the relic density, the ATLAS limit, the flavor constraints with $m_{\mathcal{G}}=30$~GeV and LZ. The first two columns refer to the predicted $V_{d_R}$. No allowed point was found in the 2F scenario with $V_{d_R}=V_{\rm CKM}$. The values $m_{I_2}=0.5$~TeV, $\La_2/\La_1=0.1$ and $\La_1=50$~TeV in the second column and $\La_2/\La_1=1.5$ in the first two columns are due to the limits of the scan, as is $m_{Z_2}\geq4$~TeV. The dependence of the lower ends on $m_{\mathcal{G}}$ is given in the text.}
\end{table}

\section{\label{sec:conclusion}Conclusions}
We have investigated the flavor-dependent $U(1)_X$ model extended by an additional Higgs doublet $\Phi$, which enables mixing between the third quark generation and the first two through renormalizable interactions. The VEV of $\Phi$ is induced by the quartic interaction $\la H^\dagger\Phi\chi_1\chi_2^*$, which also sets the leading mass scale of the additional doublet-like scalars and induces mixing between the SM-like Higgs boson and the singlets responsible for $U(1)_X$ breaking. The additional doublet also gives rise to new one-loop contributions to active neutrino masses, with one neutrino remaining massless at one-loop order.

The resulting quark mass textures suppress the mixing of $b_R$ with $s_R$ and $d_R$ by the mass ratios $m_s/m_b$ and $m_d/m_b$, respectively. Consequently, the left--right contributions to $\varepsilon_K$ from both gauge boson and scalar exchanges are reduced by a factor of approximately $m_dm_s/m_b^2\simeq2\times10^{-5}$ relative to those obtained for $V_{d_R}=V_{\rm CKM}$, allowing $U(1)_X$ breaking at a scale of a few TeV. Remarkably, this is compatible with the upper bound on $\La_2$ imposed by the thermal relic abundance of $\nu_{3R}$. Both two-component DM scenarios remain viable, with $\La_2\simeq1.3$--$8.5$~TeV for $m_{\mathcal{G}}=30$~GeV and with DM masses from the lower end of the scan, $0.5$~TeV, up to about $24$~TeV, where values of $\La_2$ above about $7.5$~TeV require a resonance. The quartic couplings of the singlets have to be large enough to compensate the loop contribution of the heavy $\nu_{3R}$ to the potential, which we have tested for singlet fields up to three times the breaking scales. By contrast, for $V_{d_R}=V_{\rm CKM}$ we find no viable point in the two-fermion scenario, in which the abundance of $\nu_{1R}$ limits $\La_1$ unless $\nu_{1R}$ is almost degenerate with another odd particle. In the fermion--scalar scenario we find a region with $\La_1\gtrsim35$~TeV and $\La_2\simeq4$--$7$~TeV for $m_{\mathcal{G}}=30$~GeV.

The impact of $\Phi$ on DM phenomenology is particularly pronounced in direct detection. The Higgs--singlet mixing, induced by $\la$ and by the portal couplings, leads to SI scattering cross sections of right-handed-neutrino DM off nucleons of almost $10^{-43}$~cm$^2$ before direct-detection constraints are imposed. Current LZ data exclude nearly all scanned points with a Higgs--singlet admixture above $10^{-3}$. In the fermion--scalar scenario, the scalar DM component can dominate the direct-detection signal even where its relic abundance is smaller. Part of the surviving parameter space in both scenarios lies within the projected sensitivity of XLZD.

Furthermore, we have shown that the accidental Goldstone boson cannot remain massless for TeV-scale $U(1)_X$ breaking owing to its flavor-changing couplings to quarks. This conclusion also applies to the original model without $\Phi$. The gauge-invariant dimension-nine operator $\chi_1^5\chi_2^{*4}$ can generate a pseudoscalar mass of $20$--$50$~GeV. Assuming that the new physics behind it couples exclusively to the scalar sector, the structure of $V_{d_R}$ and the stability of the DM components can be preserved. For the predicted $V_{d_R}$, the exchange of $\mathcal{G}$ sets the lower limit on $\La_2$ if $\La_2\ll\La_1$, whereas for comparable scales it can partly cancel the $Z_2$ contribution to $B$-meson mixing. The pseudoscalar decays promptly and opens a four-quark decay channel of the SM-like Higgs boson, with a branching ratio of up to about $10^{-3}$ for $m_{\mathcal{G}}=30$~GeV, at the edge of the reach of future Higgs factories. Characteristic LHC signatures include the decay $Z_2\to H_3\mathcal{G}$, which can have a sizable branching ratio if $H_3$ is lighter than $Z_2$, the flavor-changing decays $H_2,\mathcal{A}\to b\bar{s}+s\bar{b}$, and the decays $H_2\to Z\mathcal{G}$ and $\mathcal{A}\to h\mathcal{G}$.

\section*{Acknowledgments}
This research is funded by the Vietnam National Foundation for Science and Technology Development (NAFOSTED) under grant number NAFOSTED-TT-NCB-DL-2026-066.

\appendix
\section{\label{app:gauge}Couplings of the neutral gauge bosons}

Neglecting the effects of quark mixing on the diagonal couplings, the flavor-conserving neutral-current interactions can be written as
\bea \mathcal{L} &\supset& -eQ(f)\bar{f}\ga^\mu f A_\mu - \frac{g}{2c_W}\left[C^{Z_I}_{\nu_L}\bar{\nu}_L\ga^\mu\nu_L + C^{Z_I}_{N_{R}}\bar{N}_{R}\ga^\mu N_{R} + C^{Z_I}_{\nu_{3R}}\bar{\nu}_{3R}\ga^\mu\nu_{3R}\right.\crn
&& +\left. \bar{f}\ga^\mu \left(g_V^{Z_I}(f)-g_A^{Z_I}(f)\ga_5\right)f\right] Z_{I\mu}, 
\eea
where $I=1,2$, $f$ collectively denotes the physical charged fermions, and $N \equiv (N_{1}, N_{2})^T$ denotes the physical mass eigenstates resulting from the mixing of 
$\nu_{1R}$ and $\nu_{2R}$. For the SM-like gauge boson $Z_1$, with $t_X=g_X/g$, the couplings are
\bea C^{Z_1}_{\nu_L} &=& c_\ep+\frac{2c_Wt_Xz-\delta s_W}{\sqrt{1-\delta^2}}s_\ep,\hs C^{Z_1}_{N_{R}} = \frac{8c_Wt_Xz}{\sqrt{1-\delta^2}}s_\ep, \hs C^{Z_1}_{\nu_{3R}} = -\frac{10c_Wt_Xz}{\sqrt{1-\delta^2}}s_\ep,\\
g_V^{Z_1}(f) &=& \left(T_3(f_L)-2Q(f)s_W^2\right)c_\ep+\fr{\left(2Q(f)-T_3(f_L)\right)s_W\delta-2c_Wt_XX(f)}{\sqrt{1-\delta^2}}s_\ep,\\
g_A^{Z_1}(f) &=& T_3(f_L)\left(c_\ep-\frac{s_W\delta}{\sqrt{1-\delta^2}}s_\ep\right).
\eea 
Here $T_3(f_L)$, $Q(f)$ and $X(f)$ are the weak isospin of $f_L$, the electric charge and the $X$ charge of Table~\ref{fermion}. The couplings of $Z_2$ are obtained through the replacements $c_\ep\to s_\ep$ and $s_\ep\to -c_\ep$.

\section{\label{app:flavor}Flavor observables}

The charged scalar $\mathcal{H}_1^{\pm}$ couples to the quarks through 
\bea
\mathcal{L}_{\mathcal{H}_1^{\pm}}= -\frac{\sqrt2}{v}\,\bar{d}_i ([\Ga^{\mathcal{H}}_R]_{ij}P_R+[\Ga^{\mathcal{H}}_L]_{ij}P_L)u_{j}\,\mathcal{H}_1^{-}+\mathrm{H.c.},
\eea 
where the couplings $[\Ga^{\mathcal{H}}_{R,L}]_{ij}$ are defined as 
\bea [\Ga^{\mathcal{H}}_R]_{ij}& =& -t_{\theta_1} (V_{\text{CKM}}^{\dagger})_{ij}m_{u_j} +\sum_{k=1}^3\sum_{\beta=1}^2\left[\fr{2}{s_{2\theta_1}}(V_{d_L}^{\dagger})_{i3}(V_{u_L})_{3 k}m_{u_k}(V_{u_R}^{\dagger})_{k\beta}(V_{u_R})_{\beta j}\right], \\   
{}[\Ga^{\mathcal{H}}_L]_{ij}& =& t_{\theta_1} m_{d_i}(V_{\text{CKM}}^{\dagger})_{ij}- \sum_{k=1}^3\sum_{\beta=1}^2\left[\fr{2}{s_{2\theta_1}}(V_{d_R}^{\dagger})_{i3}(V_{d_R})_{3 k}m_{d_k}(V_{d_L}^{\dagger})_{k\beta}(V_{u_L})_{\beta j}\right].\eea 
Here, the loop-induced entries $(3,\beta)$ of $M_d$ and $(\alpha,3)$ of $M_u$ are neglected. 

\begin{itemize}
	\item $\bar{B}_q$--$B_q$ mixing

The tree-level exchanges of $Z_2$, $H_2$, $\mathcal{A}$ and $\mathcal{G}$ generate the effective Hamiltonian $\mathcal{H}^{\rm NP}_{\rm eff}=\sum_iC^q_iQ^q_i$ ($q=d,s$), with
$Q^q_{\rm VLL}=(\bar b\gamma_\mu P_Lq)^2$, $Q^q_{\rm VRR}=(\bar b\gamma_\mu P_Rq)^2$,
$Q^q_{\rm 1LR}=(\bar b\gamma_\mu P_Lq)(\bar b\gamma^\mu P_Rq)$ and $Q^q_{\rm 2LR}=(\bar bP_Lq)(\bar bP_Rq)$. At the matching scale
\bea
	C^q_{\rm VLL}&=&\frac{[\Ga^{Z_2}_L]_{bq}^2}{2m_{Z_2}^2},\hs
	C^q_{\rm VRR}=\frac{[\Ga^{Z_2}_R]_{bq}^2}{2m_{Z_2}^2},\hs
	C^q_{\rm 1LR}=\frac{[\Ga^{Z_2}_L]_{bq}[\Ga^{Z_2}_R]_{bq}}{m_{Z_2}^2},\\ 
	C^q_{\rm 2LR}&=&-\Gamma^d_{bq}\Gamma^{d*}_{qb}\left(\frac{1}{m_{H_2}^2}+\frac{1}{m_{\mathcal{A}}^2}\right),
	\label{eq:CBq}
\eea
where $[\Ga^{Z_2}_L]_{bq}=2zg_X(V^*_{d_L})_{33}(V_{d_L})_{3q}$ and $[\Ga^{Z_2}_R]_{bq}=2zg_X(V^*_{d_R})_{33}(V_{d_R})_{3q}$ are the $Z_2$ couplings of Eq.~(\ref{GaZij}), and $\Gamma^d_{ij}$ is given in Eq.~(\ref{GaSij}), with the quark masses evaluated at $m_{H_2}$. The operators $Q^q_{\rm SLL}=(\bar bP_Lq)^2$ and $Q^q_{\rm SRR}=(\bar bP_Rq)^2$ receive a contribution from $\mathcal{G}$,
\be C^q_{\rm SLL}=\frac{(g_{\mathcal{G}\bar bq}^{L})^2}{2m_{\mathcal{G}}^2},\qquad C^q_{\rm SRR}=\frac{(g_{\mathcal{G}\bar bq}^{R})^2}{2m_{\mathcal{G}}^2},\label{CSLL}\ee
where the couplings of Sect.~\ref{sec:Gcoup} are written as $\mathcal{L}\supset i\mathcal{G}\,\bar b\,(g^R_{\mathcal{G}\bar bq}P_R-g^L_{\mathcal{G}\bar bq}P_L)\,q+\mathrm{H.c.}$, with the quark masses at $m_{\mathcal{G}}$; in addition, $C^q_{\rm 2LR}$ receives the term $-g^L_{\mathcal{G}\bar bq}g^R_{\mathcal{G}\bar bq}/m_{\mathcal{G}}^2$. In terms of the right-hand side of Eq.~(\ref{KG}), denoted by $K_{ij}$, the couplings are $g^R_{\mathcal{G}\bar bq}=K_{bq}/f_{\mathcal{G}}$ and $g^L_{\mathcal{G}\bar bq}=K_{qb}^*/f_{\mathcal{G}}$. The term in $C^q_{\rm 2LR}$ is negligible for the predicted $V_{d_R}$, but it dominates for $V_{d_R}=V_{\rm CKM}$, where $g^L_{\mathcal{G}\bar bq}=-g^R_{\mathcal{G}\bar bq}$, and reverses the sign of the contribution. At leading order, the operators $Q^q_{\rm SLL,SRR}$ mix with their color-crossed counterparts $\widetilde Q^q_{\rm SLL}=(\bar b^iP_Lq^j)(\bar b^jP_Lq^i)$ and $\widetilde Q^q_{\rm SRR}$,
\be C^q_{\rm SLL}(\mu_b)=\big(0.983\,\eta_{\mathcal{G}}^{-0.63}+0.017\,\eta_{\mathcal{G}}^{0.718}\big)C^q_{\rm SLL},\qquad\widetilde C^q_{\rm SLL}(\mu_b)=0.064\,\big(\eta_{\mathcal{G}}^{0.718}-\eta_{\mathcal{G}}^{-0.63}\big)C^q_{\rm SLL},\label{CSLLrun}\ee
with $\eta_{\mathcal{G}}=\alpha_s(m_{\mathcal{G}})/\alpha_s(\mu_b)$, and the same holds for $L\to R$. They add $-\frac58R_q^2(C^q_{\rm SLL}+C^q_{\rm SRR})B^{(2)}_{B_q}+\frac18R_q^2(\widetilde C^q_{\rm SLL}+\widetilde C^q_{\rm SRR})B^{(3)}_{B_q}$ to the bracket of Eq.~(\ref{eq:M12Bq}), with $B^{(2,3)}_{B_s}=0.817$, $0.816$ and $B^{(2,3)}_{B_d}=0.769$, $0.747$~\cite{Dowdall:2019bea}. They also arise from the difference between the exchange of the CP-even scalars, including the small flavor-violating coupling of $h$, and that of $\mathcal{A}$, which changes $\Delta M_{B_{s,d}}$ by less than $1\%$ in the allowed region of Sect.~\ref{sec:DM}. Of this difference we include only the part due to $m_{H_2}\neq m_{\mathcal{A}}$.
The coefficients are evolved at leading order with $n_f=5$ from $\mu_H$ to $\mu_b=m_b(m_b)$~\cite{Buras:2000if,Buras:2001ra},
\bea
	C^q_{\rm VLL,VRR}(\mu_b)&=&\eta_5^{6/23}\,C^q_{\rm VLL,VRR},\hs
	C^q_{\rm 1LR}(\mu_b)=\eta_5^{3/23}\,C^q_{\rm 1LR},\\ 
	C^q_{\rm 2LR}(\mu_b)&=&\eta_5^{-24/23}\,C^q_{\rm 2LR}
	+\frac23\big(\eta_5^{3/23}-\eta_5^{-24/23}\big)C^q_{\rm 1LR},
	\label{eq:CBqrun}
\eea 
with $\eta_5=\alpha_s(\mu_H)/\alpha_s(\mu_b)$, where $\mu_H=m_{Z_2}$ for the $Z_2$ terms and $\mu_H=m_{H_2}$ for the scalar term of $C^q_{\rm 2LR}$. The new-physics part of the mixing amplitude is
\bea
	M_{12}^{q,\rm NP}&=&\frac{f_{B_q}^2m_{B_q}}{3}\bigg[\big(C^q_{\rm VLL}+C^q_{\rm VRR}\big)B^{(1)}_{B_q}\crn
	&&	-\frac{1}{2}\Big(R_q^2+\frac32\Big)C^q_{\rm 1LR}B^{(5)}_{B_q}
	+\frac{3}{4}\Big(R_q^2+\frac16\Big)C^q_{\rm 2LR}B^{(4)}_{B_q}\bigg],
	\label{eq:M12Bq}
\eea
with $R_q=m_{B_q}/[m_b(\mu_b)+m_q(\mu_b)]$, $f_{B_s}=230.3$~MeV and $f_{B_d}=190.0$~MeV~\cite{FLAG:2024oxs}, and the $\overline{\rm MS}$ bag parameters at $\mu_b=4.162$~GeV, $B^{(1,4,5)}_{B_s}=0.813$, $1.033$, $0.941$ and $B^{(1,4,5)}_{B_d}=0.806$, $1.077$, $0.973$~\cite{Dowdall:2019bea}.\footnote{The operators of Ref.~\cite{Dowdall:2019bea} are $O_4=[\bar b^i(1-\gamma_5)q^i][\bar b^j(1+\gamma_5)q^j]$ and $O_5=[\bar b^i(1-\gamma_5)q^j][\bar b^j(1+\gamma_5)q^i]$, so that $Q^q_{\rm 2LR}=O_4/4$ and, after a Fierz rearrangement, $Q^q_{\rm 1LR}=-O_5/2$. The constants $3/2$ and $1/6$ in Eq.~(\ref{eq:M12Bq}) belong to the normalization of $B^{(4,5)}$ in that reference. In Eq.~(\ref{eq:M12K}) for the kaon they are absorbed into the bag parameters.} The SM amplitude is
\bea
	M_{12}^{q,\rm SM}=\frac{G_F^2m_W^2}{12\pi^2}f_{B_q}^2m_{B_q}\hat B_{B_q}\eta_B S_0(x_t)(V^*_{tb}V_{tq})^2,
\eea 
where $S_0$ is the Inami--Lim function~\cite{Inami:1980fz} and $\eta_B$ the NLO QCD correction~\cite{Buras:2012dp}; we fix its modulus by the SM prediction, $2|M_{12}^{q,\rm SM}|=\Delta M_{B_q}^{\rm SM}$. The observable is then
\bea
	\mathcal{R}_{B_q}=\frac{\Delta M_{B_q}^{\rm SM+NP}}{\Delta M_{B_q}^{\rm SM}}=\left|1+\frac{M_{12}^{q,\rm NP}}{M_{12}^{q,\rm SM}}\right|.
	\label{eq:epsBq}
\eea
The operator $Q^q_{\rm 1LR}$ and its mixing into $Q^q_{\rm 2LR}$ are enhanced by the matrix elements and by the large anomalous dimensions, and they contribute with the opposite sign to $Q^q_{\rm VLL}$. For $V_{d_R}=V_{d_L}$ their contribution would be about six times larger than that of $Q^q_{\rm VLL}+Q^q_{\rm VRR}$, whereas for the entries of Eq.~(\ref{VdRpred}) it merely reduces the $Z_2$ contribution to $\Delta M_{B_s}$ by about $20\%$ and that to $\Delta M_{B_d}$ by $1\%$.

\item $K$ meson mixing

The $K^0$--$\bar K^0$ system involves the same operators and, without the $\mathcal{G}$ term, the same matching conditions, with $b\to s$ and $q\to d$, i.e. $Q^K_{\rm VLL}=(\bar s\gamma_\mu P_Ld)^2$, $C^K_{\rm VLL}=[\Ga^{Z_2}_L]_{sd}^2/(2m_{Z_2}^2)$ and so on. As for the $B_q$ mesons, the operators $(\bar sP_{L,R}d)^2$ arise only from $\mathcal{G}$ exchange and from the difference between the CP-even and CP-odd scalar exchange. For the predicted $V_{d_R}$ they change $\varepsilon_K$ by about $10^{-3}$ or less in the allowed region and are neglected.
The coefficients are evolved at leading order from $\mu_H$ to $m_b$ with $n_f=5$ and from $m_b$ to
$\mu_K=3$~GeV with $n_f=4$~\cite{Buras:2000if,Buras:2001ra},
\bea
	C^K_{\rm VLL,VRR}(\mu_K)&=&\eta_5^{6/23}\eta_4^{6/25}\,C^K_{\rm VLL,VRR},\hs
	C^K_{\rm 1LR}(\mu_K)=\eta_5^{3/23}\eta_4^{3/25}\,C^K_{\rm 1LR},\\
	C^K_{\rm 2LR}(\mu_K)&=&\eta_5^{-24/23}\eta_4^{-24/25}\,C^K_{\rm 2LR}
	\crn &&+\frac23\Big[\eta_4^{-24/25}\big(\eta_5^{3/23}-\eta_5^{-24/23}\big)
	+\big(\eta_4^{3/25}-\eta_4^{-24/25}\big)\eta_5^{3/23}\Big]C^K_{\rm 1LR},
	\label{eq:CKrun}
\eea 
with $\eta_5=\alpha_s(\mu_H)/\alpha_s(m_b)$ and $\eta_4=\alpha_s(m_b)/\alpha_s(\mu_K)$, where
$\mu_H=m_{Z_2}$ for the $Z_2$ terms and $\mu_H=m_{H_2}$ for the scalar term of $C^K_{\rm 2LR}$.
The new-physics part of the mixing amplitude is
\bea
	M_{12}^{K,\rm NP}=\frac{f_K^2m_K}{3}\left[\big(C^K_{\rm VLL}+C^K_{\rm VRR}\big)B^{(1)}_K
	-\frac{R_K^2}{2}\,C^K_{\rm 1LR}B^{(5)}_K+\frac{3R_K^2}{4}\,C^K_{\rm 2LR}B^{(4)}_K\right]_{\mu_K},
	\label{eq:M12K}
\eea
with $ R_K=\frac{m_K}{m_s(\mu_K)+m_d(\mu_K)}$, $f_K=155.7$~MeV, $R_K^2\simeq30$ and the $\overline{\rm MS}$ bag parameters at 3~GeV
$B^{(1,4,5)}_K=0.524$, $0.897$, $0.688$~\cite{Boyle:2024gge}, in the normalization used by
FLAG~\cite{FLAG:2024oxs}. The observables are
\bea
	\varepsilon_K=\frac{\kappa_\varepsilon e^{i\varphi_\varepsilon}}{\sqrt2\,(\Delta M_K)_{\rm exp}}\,
	{\rm Im}\,M_{12}^K,\hs
	\Delta M_K=2\,{\rm Re}\,M_{12}^K,\hs M_{12}^K=M_{12}^{K,\rm SM}+M_{12}^{K,\rm NP},
	\label{eq:epsK}
\eea
with $\varphi_\varepsilon\simeq43.5^\circ$ and $\kappa_\varepsilon=0.94\pm0.02$, which accounts for
long-distance effects and ${\rm Im}A_0$~\cite{Buras:2010pza}.

In both cases considered in Sect.~\ref{sec:fcnc}, $V_{d_R}$ from Eq.~(\ref{VdRpred}) and $V_{d_R}=V_{\rm CKM}$, every
coefficient $C^K_i$ is proportional to $\lambda_t^2$, as is the top-quark part of the SM amplitude,
$M_{12}^{K,tt}=\frac{G_F^2m_W^2}{12\pi^2}f_K^2m_K\hat B_K\eta_{tt}S_0(x_t)\lambda_t^2$, with
$\hat B_K=0.7625$~\cite{FLAG:2024oxs}, $\eta_{tt}=0.5765$~\cite{Buras:1990fn} and
$x_t=m_t^2(m_t)/m_W^2$. The ratio $r_K=M_{12}^{K,\rm NP}/M_{12}^{K,tt}$ is therefore real, and
\be
	\varepsilon_K^{\rm NP}=r_K\,\varepsilon_K^{tt},\hs \Delta M_K^{\rm NP}=r_K\,\Delta M_K^{tt},	\hs |\varepsilon_K^{tt}|= 1.49\times10^{-3},\hs \Delta M_K^{tt}=4.4\times10^{-3}(\Delta M_K)_{\rm exp}.
	\label{eq:rK}
\ee
For a general $V_{d_R}$, $\varepsilon_K^{\rm NP}=\varepsilon_K^{tt}\,{\rm Im}(r_K\lambda_t^2)/{\rm Im}(\lambda_t^2)$.
\item Rare decay $B_s\to \mu^+\mu^-$

The flavor-changing couplings of $Z_2$, $[\Ga^{Z_2}_{L,R}]_{ij}$, and of $H_2$ and $\mathcal{A}$, $\Gamma^d_{ij}$, also contribute to $B_s\to\mu^+\mu^-$ at tree level, with the Wilson coefficients 
\bea 
	C_9^{\text{NP}} &=&\frac{[\Ga^{Z_2}_L]_{sb}m_W^2}{g\,c_W V_{tb}V^*_{ts}}\fr{(4\pi)^2}{e^2}\fr{ g_V^{Z_2}(\mu)}{m_{Z_2}^2}, \hs C_{10}^{\text{NP}}=-\frac{[\Ga^{Z_2}_L]_{sb}m_W^2}{g\,c_W V_{tb}V^*_{ts}}\fr{(4\pi)^2}{e^2}\fr{ g_A^{Z_2}(\mu)}{m_{Z_2}^2}, \\
C_{S} &=&-\fr{\pi^2}{e^2}\fr{2\sqrt{2}g}{G_FV_{tb} V^*_{ts}}\frac{\Ga^d_{sb}}{m_{H_2}^2m_W}t_{\theta_1} m_{\mu}, \hs C'_{S} =-\fr{\pi^2}{e^2}\fr{2\sqrt{2}g}{G_FV_{tb} V^*_{ts}}\frac{(\Ga^d_{bs})^*}{m_{H_2}^2m_W}t_{\theta_1} m_{\mu},
\\
C_{P}&=&\fr{\pi^2}{e^2}\fr{2\sqrt{2}g}{G_FV_{tb} V^*_{ts}}\frac{\Ga^d_{sb}}{m_{\mathcal{A}}^2m_W}t_{\theta_1} m_{\mu}, \hs C'_{P}=-\fr{\pi^2}{e^2}\fr{2\sqrt{2}g}{G_FV_{tb} V^*_{ts}}\frac{(\Ga^d_{bs})^*}{m_{\mathcal{A}}^2m_W}t_{\theta_1} m_{\mu}. \label{WCs}
\eea 
The primed coefficients $C_{9,10}^{\prime\text{NP}}$ follow from $[\Ga^{Z_2}_L]_{sb}\to[\Ga^{Z_2}_R]_{sb}$. The ratio of the time-integrated branching fractions is given by
\be
\mathcal{R}_{B_s\to\mu^+\mu^-}=\fr{\mathrm{BR}(B_s\to\mu^+\mu^-)_{\text{SM+NP}}}{\mathrm{BR}(B_s\to\mu^+\mu^-)_{\text{SM}}}=\fr{1+\mathcal{A}_{\Delta\Ga}y_s}{1+y_s}\fr{|P|^2+|S|^2}{|C^\mathrm{SM}_{10}|^2},
\ee
where $y_s=\Delta\Ga_s/(2\Ga_s)$ and
\bea
P&=&C^{\text{SM}}_{10}+C^{\text{NP}}_{10}-C_{10}^{\prime\text{NP}}+\fr{m_{B_s}^2}{2m_\mu (m_b+m_s)}(C_P-C_P'),\\
S&=&\sqrt{1-\fr{4m_\mu^2}{m_{B_s}^2}}\fr{m_{B_s}^2}{2m_\mu (m_b+m_s)}(C_S-C_S').
\eea
The observable $\mathcal{A}_{\Delta\Ga}$ takes the value $1$ in the SM. In the presence of NP contributions, it is modified as follows~\cite{Buras:2013uqa}
\be
\mathcal{A}_{\Delta\Ga}=\fr{|P|^2\cos(2\phi_P-\phi_s^{\text{NP}})-|S|^2\cos(2\phi_S-\phi_s^{\text{NP}})}{|P|^2+|S|^2},
\ee
where $\phi_P=\arg(P/C_{10}^{\mathrm{SM}})$ and $\phi_S=\arg(S/C_{10}^{\mathrm{SM}})$. Taking into account the conjugate flavor structures of the quark currents in the $\Delta B=2$ and $\Delta B=1$ effective Hamiltonians adopted above, the NP mixing phase entering this expression is given by $\phi_s^{\mathrm{NP}}=-\arg(1+M_{12}^{s,\mathrm{NP}}/M_{12}^{s,\mathrm{SM}})$. We take $y_s=0.0593$.

\item Radiative decay $\bar{B}\to X_s\gamma$

The charged scalar $\mathcal{H}_1^{\pm}$ contributes at one loop to the dipole coefficients $C^{(\prime)}_7$ and $C^{(\prime)}_8$ of $\bar B\to X_s\gamma$; the primed coefficients follow from $P_R\to P_L$. The unprimed ones are \cite{Duy:2024txy}
\bea  
&&  C_{7}^{\mathcal{H}_1^{\pm}}(m_{\mathcal{H}_1^{\pm}})=t_{\theta_1}^2\fr{m_t^2}{m_{\mathcal{H}_1^{\pm}}^2}\left[\fr{1}{3} f_{\gamma}\left(\fr{m_t^2}{m_{\mathcal{H}_1^{\pm}}^2}\right)-f^{\prime}_{\gamma} \left(\fr{m_t^2}{m_{\mathcal{H}_1^{\pm}}^2}\right)\right], \\
&& C_{8}^{\mathcal{H}_1^{\pm}}(m_{\mathcal{H}_1^{\pm}} )= t_{\theta_1}^2\fr{m_t^2}{m_{\mathcal{H}_1^{\pm}}^2}\left[\fr{1}{3} f_{g}\left(\fr{m_t^2}{m_{\mathcal{H}_1^{\pm}}^2}\right)-f^{\prime}_{g} \left(\fr{m_t^2}{m_{\mathcal{H}_1^{\pm}}^2}\right)\right].  \label{WCbsg}\eea
The loop functions $f_{\ga,g}$ and $f'_{\ga,g}$ are defined by 
\bea
f_{\gamma}(x)&=&\fr{(7-5x-8x^2)}{24(x-1)^3}+\fr{x(3x-2)}{4(x-1)^4} \ln{x}, \hs 
f^{\prime}_{\gamma}(x)=\fr{(3-5x)}{12(x-1)^2}+\fr{(3x-2)}{6(x-1)^3}\ln{x}, \\ 
f_{g}(x)&=&\fr{2+5x-x^2}{8(x-1)^3}-\fr{3x}{4(x-1)^4}\ln{x}, \hs 
f^{\prime}_{g}(x)=\fr{3-x}{4(x-1)^2}-\fr{1}{2(x-1)^3}\ln{x} \label{loopf}.
\eea
The coefficients in Eq.~(\ref{WCbsg}) are generated when the top quark and $\mathcal{H}_1^{\pm}$ are integrated out together, and are evaluated at the electroweak matching scale $\mu_0=160$ GeV, at which new-physics contributions enter the next-to-next-to-leading-order (NNLO) analysis \cite{Misiak:2026sqy} (for $m_{\mathcal{H}^{\pm}_1}\gg m_t$, the logarithm $\ln({m_{\mathcal{H}_1^{\pm}}^2/m_t^2})$ is included in the loop functions Eq. (\ref{loopf})). Including the QCD evolution down to $\mu\sim\mu_b$, the branching ratio reads 
\bea
\mathrm{BR}(\bar{B}\to X_s\gamma)=10^{-4}\times [3.54\pm 0.14-8.51\Delta C_7-2.16\Delta C_8] ,
\eea 
where $\Delta C_{7,8}=C^{\mathcal{H}_1^{\pm}}_{7,8}(\mu_0)$ and quadratic terms in $\Delta C_{7,8}$ are neglected.
\end{itemize}

\section{\label{app:G}Charges and fermion couplings of $\mathcal{G}$}

Let $q_i$ be the $U(1)_G$ charges of $H$, $\Phi$, $\chi_1$ and $\chi_2$, and $\mathcal{V}_i$ the corresponding VEVs as in Eq.~(\ref{ghGG}). The symmetry shifts the pseudoscalars by $A_i\to A_i+q_i\mathcal{V}_i\vartheta$, so its Goldstone boson has the components
\be a_i=\frac{q_i\mathcal{V}_i}{\mathcal{N}},\hs \mathcal{N}^2=\sum_iq_i^2\mathcal{V}_i^2.\ee
The $\la$ term must be invariant, which is the condition~(\ref{Gzero}), and $\mathcal{G}$ must be orthogonal to the directions of hypercharge and $X$:
\be -q_1+q_2+q_3-q_4=0,\hs v_1^2q_1+v_2^2q_2=0,\hs 2v_2^2q_2+8\La_1^2q_3+10\La_2^2q_4=0.\ee
Up to a common factor the solution is
\be q_1=\frac{v_2^2}{v^2}(4\La_1^2+5\La_2^2),\hs q_2=-\frac{v_1^2}{v^2}(4\La_1^2+5\La_2^2),\hs q_3=5\La_2^2+\frac{v_1^2v_2^2}{v^2},\hs q_4=-4\La_1^2+\frac{v_1^2v_2^2}{v^2}.\label{Gq}\ee
From these charges we obtain the exact result $1/f_{\mathcal{G}}=|q_2-q_1|/\mathcal{N}=(4\La_1^2+5\La_2^2)/\mathcal{N}$, which reduces to Eq.~(\ref{Gcharge}) for $v\ll\La$, and $|a_1|/v_1=v_2^2/(v^2f_{\mathcal{G}})$.

Neglecting the loop-induced entries $(M_d)_{3\bet}$, the matrix $M_\Phi$ in Eq.~(\ref{Gmat}) contains only the $(\al,3)$ entries of $M_d$. Its elements in the mass basis, corresponding to $\bar d_{iL}d_{jR}$, are
\be (V_{d_L}^\dagger M_\Phi V_{d_R})_{ij}=m_{d_i}(V_{d_R}^*)_{3i}(V_{d_R})_{3j}-V_{ti}^*V_{tj}\,m_{d_j}.\label{KG}\ee
For $i=1,2$ and $j\neq i$, the first term is negligible because of Eq.~(\ref{VdRpred}), yielding Eq.~(\ref{Gff}). For $i=j=3$, the matrix element reduces approximately to $m_b(1-|V_{tb}|^2)$. The diagonal coupling of the $b$ quark is then
\be |g_{\mathcal{G}bb}|=\frac{m_b}{f_{\mathcal{G}}}\left|\frac{v_2^2}{v^2}-(1-|V_{tb}|^2)\right|.\ee
Since charged leptons couple only to $H$, only the first term of Eq.~(\ref{Gmat}) contributes.

For the comparison case $V_{d_R}=V_{\rm CKM}$ the entries $(M_d)_{3\bet}$ are not negligible. We assume that they are generated by the operator in Eq.~(\ref{dim6}), whose phase contains $\mathcal{G}$ with the opposite sign to that of $\Phi$. The off-diagonal couplings are then still given by the right-hand side of Eq.~(\ref{KG}), which becomes $(m_{d_i}-m_{d_j})V_{ti}^*V_{tj}$, so that both chiralities couple with equal strength.

\section{\label{app:op}The dimension-nine operator}

Besides the operator in Eq.~(\ref{DeltaV}), additional dimension-nine operators can be constructed by replacing one or more factors of $\chi_1\chi_2^*$ with $\Phi^\dagger H$. Their contributions to the mass of $\mathcal{G}$ are suppressed by corresponding powers of $v_1v_2/(\La_1\La_2)$. The dimension-seven operator $\bar l_L\tilde H\nu_{3R}\chi_1^{*2}\chi_2$ also explicitly breaks $U(1)_G$. However, since it violates the parity $\nu_{3R}\to-\nu_{3R}$, it must be suppressed by a much higher new-physics scale to ensure the cosmological stability of $\nu_{3R}$ (Sect.~\ref{sec:model}).

The corrections to the CP-even mass matrix induced by the operator in Eq.~(\ref{DeltaV}) can be compensated exactly by appropriate shifts of $\mu_{3,4}^2$ and the quartic couplings,
\be \la_3\to\la_3+\frac{15\,\mathcal{C}}{2\La_1^4},\hs \la_4\to\la_4+\frac{4\,\mathcal{C}}{\La_2^4},\hs \la_{11}\to\la_{11}+\frac{20\,\mathcal{C}}{\La_1^2\La_2^2},\hs \mathcal{C}=\frac{c\La_1^5\La_2^4}{8\sqrt2 M^5}\simeq\frac{m_{\mathcal{G}}^2\La_1^2\La_2^2}{16\La_1^2+25\La_2^2}.\ee
In the allowed region of Sect.~\ref{sec:DM}, the required relative shifts are at most about $1\%$.

For the parameter region of Sect.~\ref{sec:DM}, $m_{\mathcal{G}}=30$~GeV and $c=1$ correspond to $M\simeq10$--$440$~TeV for the predicted $V_{d_R}$, at least five times $\La_{1,2}$ and more than twice the dark-matter masses. This operator is not included in the one-loop test of Sect.~\ref{sec:model}. For the allowed points it does not produce a deeper point for $x_i<3\La_i$; this happens only at larger fields, where the effective description is no longer reliable.

As an example of a completion, consider two heavy singlets $\zeta_1$ and $\zeta_2$ with $X=2z$ and $14z$. The couplings $\zeta_1\chi_1\chi_2^*$, $\chi_1^2\zeta_1^*\zeta_2^*$ and $\chi_2^*\zeta_1^{*2}\zeta_2$ generate Eq.~(\ref{DeltaV}) by tree-level exchange. Both singlets are $\mathbb{Z}_2$-even and have no renormalizable Yukawa couplings to fermions. The extended scalar potential can be made bounded from below by an appropriate choice of its quartic couplings.

\bibliography{combine}

\end{document}